\documentclass[sigconf]{acmart}
\usepackage{latexml}
\iflatexml
  \makeatletter
  \def\lx@keywords@name{Keywords}
  \makeatother
  \newcommand{\experimenttable}[1]{#1}
\else
  \newcommand{\experimenttable}[1]{\sbox{\experimentbox}{#1}}
\fi
\AtBeginDocument{%
  }

\iflatexml

\else
\copyrightyear{2027}
\acmYear{2027}
\setcopyright{cc}
\setcctype{by}
\fi
\acmConference[CHI '27]{Proceedings of the 2027 CHI Conference on Human Factors in Computing Systems}{May 10--14, 2027}{Pittsburgh, PA, USA}
\acmBooktitle{Proceedings of the 2027 CHI Conference on Human Factors in Computing Systems (CHI '27), May 10--14, 2027, Pittsburgh, PA, USA}
\acmDOI{10.1145/3856830.3877159}
\acmISBN{979-8-4007-3071-9/2027/05}

\usepackage{tabularx}
\usepackage{setspace}
\iflatexml\else\usepackage{needspace}\fi
\usepackage{pdflscape,longtable,array}
\iflatexml\else\usepackage{tabularray}\fi
\usepackage{placeins}
\usepackage{multirow,colortbl}
\definecolor{significantgreen}{HTML}{e6fcd9}
\usepackage{textcomp}
\usepackage{hyperref}

\usepackage[normalem]{ulem}
\usepackage[textsize=scriptsize,color=orange!20,bordercolor=orange!60,linecolor=orange!60]{todonotes}
\newif\ifrevisionmarkup

\revisionmarkupfalse

\definecolor{revaddcolor}{HTML}{1F5FBF}
\definecolor{revdelcolor}{HTML}{C0392B}
\ifrevisionmarkup
  \newcommand{\revadd}[1]{{\color{revaddcolor}#1}}
  \newcommand{\revdel}[1]{{\color{revdelcolor}\sout{#1}}}
  \newcommand{\revnote}[1]{\todo{#1}}
  \newcommand{\revtag}[1]{\textsuperscript{\textcolor{orange}{[#1]}}}
  \newenvironment{revblock}{\color{revaddcolor}}{}
\else
  \newcommand{\revadd}[1]{#1}
  \newcommand{\revdel}[1]{}
  \newcommand{\revnote}[1]{}
  \newcommand{\revtag}[1]{}
  \newenvironment{revblock}{}{}
\fi

\ifPDFTeX
  \DeclareUnicodeCharacter{2032}{\ensuremath{\prime}}
\fi

\newsavebox{\experimentbox}
\newlength{\experimentnoteswidth}

\begin{document}

\title[Guidelines for Using LLM-Based Personas in Automated Evaluation]{Guidelines for Using LLM-Based Personas in Automated Evaluation: Lessons from 27 Human-Centered Datasets}

\author{Mingyuan Zhong}
\orcid{0000-0003-3184-759X}
\affiliation{%
  \institution{University of Washington}
  \city{Seattle}
  \state{Washington}
  \country{USA}
}
\email{myzhong@cs.washington.edu}

\author{James Fogarty}
\orcid{0000-0001-9194-934X}
\affiliation{%
  \institution{University of Washington}
  \city{Seattle}
  \state{Washington}
  \country{USA}
}
\email{jfogarty@cs.washington.edu}

\author{Jacob O. Wobbrock}
\orcid{0000-0003-3675-5491}
\affiliation{%
  \institution{University of Washington}
  \city{Seattle}
  \state{Washington}
  \country{USA}
}
\email{wobbrock@uw.edu}


\begin{abstract}
LLM personas are increasingly used in human-centered evaluation tasks, including user experience and accessibility evaluation, yet their effectiveness across tasks remains under-explored.
There is especially strong concern when LLMs \revdel{stand in for}\revadd{are used to represent} people with different needs and lived experiences.
We surveyed and analyzed 27 open datasets to investigate: (1)~when to use persona-based prompting, (2)~how to utilize a person's history, and (3)~how to estimate a group's distribution of opinions.
Our findings include: personas can help detect user-specific issues but may also increase false positives;
an individual's rating history can improve prediction accuracy, but not item ranking alignment;
prompting with multiple different personas on the same question provides little additional predictive value compared to prompting only once. 
We synthesize all our findings into 11 design guidelines.
Although our experiments focus on structured tasks, they reveal strategies and risks that may inform more complex persona applications.

\end{abstract}





\maketitle

\raggedbottom

\section{Introduction}


Personas have long been used to interpret and represent users in HCI~\cite{salminen2022usecases}.
Recent adoption of LLMs across HCI~\cite{pang2025llmification} have incorporated persona to simulate user responses~\cite{benharrak2024writer,xiang2024simuser}, adapt to prior user behavior~\cite{salemi2024lamp}, and generate responses intended to reflect populations~\cite{cao2025survey,bui2025mixture}.
However, the use of personas has been debated because they can encode designers' assumptions and stereotypes~\cite{marsden2016stereotypes}.
Data-driven personas can additionally be biased by underlying data, algorithms, and representation of user groups~\cite{salminen2020ethics,salminen2021harmful}.
LLM-based personas are also found to diverge from human behavior~\cite{hamalainen2023synthetic,wang2025flatten}.
Despite limitations, as prior work on data-driven personas argues~\cite{salminen2021harmful}, these challenges do not preclude useful applications.
Instead, they should motivate better methods and evaluation.

\revadd{In this paper, we use \textit{persona} to refer to a representation of a user group.
We focus on three forms:
(1)~\textit{traditional personas,} which are specific and ``hypothetical archetypes of actual users''~\cite{cooper2004inmates};}
\revadd{(2)~}\textit{data-driven personas,} \revdel{further utilize empirical data from surveys and observed behavior}\revadd{which are representations derived from survey or behavioral data}\revdel{to improve accuracy and relevance}~\cite{mcginn2008datadriven,zhang2016datadriven}; and
\revadd{(3)~\textit{sets of personas,} which are used to represent a population and cover its demographic variation~\cite{salminen2022morepersonas}.}\revnote{R3: defines persona and the three forms we evaluate.}

\begingroup
\small\setstretch{1}
\definecolor{guidelinedo}{HTML}{397F83}
\definecolor{guidelinedont}{HTML}{8E6139}
\definecolor{guidelinelabel}{HTML}{253238}
\definecolor{guidepanel}{HTML}{F3F4F5}
\newlength{\guidelineindent}
\settowidth{\guidelineindent}{{\fontseries{b}\selectfont G11:}}
\addtolength{\guidelineindent}{0.6em}
\newcommand{\guidelinetitle}[1]{\guidelinetitlerow#1\guidelinetitleend}
\def\guidelinetitlerow#1: #2\guidelinetitleend{\begingroup\leftskip=0pt\relax\hangindent=\guidelineindent\hangafter=1\noindent{\fontseries{b}\selectfont\makebox[\guidelineindent][l]{#1}#2}\par\endgroup}
\newcommand{\guidelinenote}[3]{\par\vspace{1.5pt}\begingroup\footnotesize\leftskip=\guidelineindent\relax\hangindent=4.8em\hangafter=1\noindent\makebox[4.8em][l]{\textcolor{#1}{\scriptsize\bfseries #2}}#3\par\endgroup}
\newcommand{\guidelinefinding}[1]{\par\vspace{1.5pt}\begingroup\footnotesize\leftskip=\guidelineindent\relax\noindent #1\par\endgroup}
\newlength{\guideplotwidth}
\setlength{\guideplotwidth}{.272\textwidth}
\newcommand{\guideplots}[2]{%
  \vbox{\offinterlineskip
    \hbox{#1}%
    \vskip 2pt
    \hbox{#2}}}
\newcommand{\guideheading}[3]{%
  \makebox[\dimexpr\textwidth-12pt\relax][l]{%
    \hyperref[rq#1]{\textbf{RQ#1\quad#2}}\quad#3%
    \hfill Section~\ref{sec:guidelines-rq#1}}}
\begin{table*}[t]
\centering\small\setstretch{1}
\caption{Guidelines for using LLM-based personas, with supporting experiments (E1--E6) and visual summaries of key findings.}
\label{tab:guidelines-summary}
\Description{Eleven guidelines grouped by research question. In E1, persona prompting increases separation between items that human raters flagged as problems and those they did not flag. Gray shading shows overlap. Color shows changes from neutral, with shifts enlarged threefold. A lower decision threshold increases false positives and reduces false negatives. Across text and image tasks, the per-person average of few-shot and calibrated history scores shows lower normalized mean absolute error but no reduction in pairwise ranking error. Points show 0, 1, 5, and 12 past ratings. Error bars show 95 percent confidence intervals for each mean. Dashed lines and shaded bands show the mean error and its 95 percent confidence interval for neutral prompting with no history. For cases with at least 10 ratings and human means from 45 to 55 on a 0 to 100 scale, gray shading shows human ratings, a dashed teal line shows direct LLM predictions, and a solid bronze line shows calibrated predictions. Calibration improves the fit to non-bimodal human ratings. The calibrated LLM distribution follows the average of 102 non-bimodal cases closely but misses the central dip in the average of 33 bimodal cases. The plots use separate vertical scales. When humans disagree strongly, ratings from the ten-member LLM panel have a much lower standard deviation than human ratings. The shaded band shows the 95 percent bootstrap confidence interval for the fitted panel curve.}
\iflatexml
\renewcommand{\guideheading}[3]{\hyperref[rq#1]{\textbf{RQ#1\quad#2}}\quad#3\quad Section~\ref{sec:guidelines-rq#1}\par}
\renewcommand{\guidelinetitle}[1]{\textbf{#1}\par}
\renewcommand{\guidelinefinding}[1]{#1\par}
\renewcommand{\guidelinenote}[3]{\textbf{#2}\quad#3\par}
\guideheading{1}{Judgments}{How do persona framing and task relevance affect LLM judgment?}
\begin{tabularx}{\linewidth}{Xl}\toprule
{\guidelinetitle{G1: Use personas or relevant needs to support problem detection on user-dependent tasks.}
\guidelinefinding{Personas and relevant needs help models understand the context that may otherwise be overlooked~\cite{sun2025personal}. \revadd{The reduction in false negatives varied between datasets.}\revtag{R1}}
\guidelinenote{guidelinelabel}{PERSONA}{``You are a reader of Spanish who finds complex words difficult to understand.''}
\guidelinenote{guidelinelabel}{NEED}{``Text written in plain, simple language that avoids complex words.''}
} & \hyperref[exp:1]{E1}, \hyperref[exp:2]{E2}\\
{\guidelinetitle{G2: Expect more false positives when using persona or need-based prompting.}
\guidelinefinding{Feedback generated using personas or needs can be a starting point for manual investigation. Review flagged items and anticipate more false positives.}
} & \hyperref[exp:1]{E1}\\
{\guidelinetitle{G3: Avoid prompting with irrelevant needs.}
\guidelinefinding{Unrelated attributes can introduce assumptions or stereotypes about people. \revadd{The increase in error from irrelevant needs varies between datasets.}\revtag{R1}}
} & \hyperref[exp:1]{E1}, \hyperref[exp:2]{E2}\\
\bottomrule\end{tabularx}\par
\mbox{\begin{minipage}{196.079pt}\centering\lxAddClass{ltx_flex_cell}\includegraphics[width=196.079pt,alt={Persona prompting reduces overlap between positive and negative cases.}]{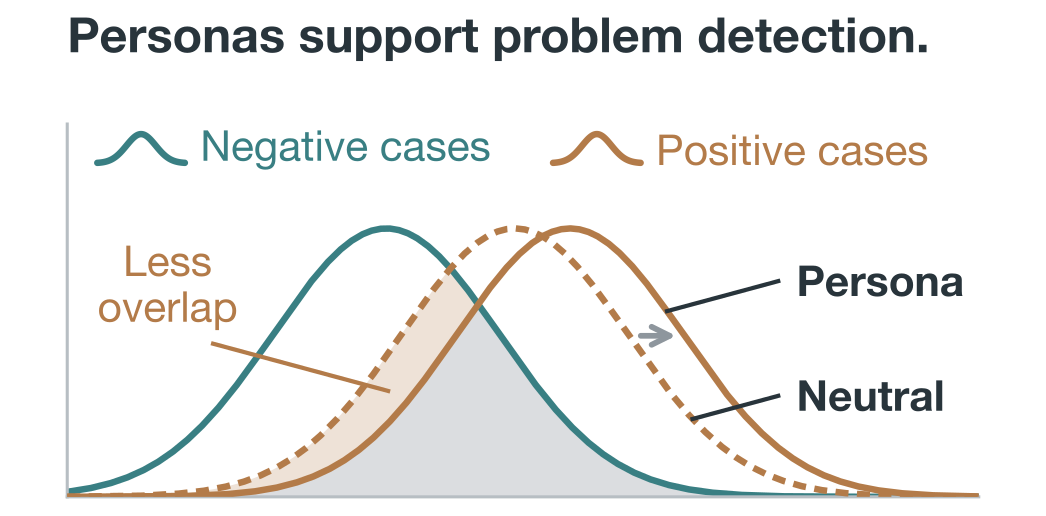}\end{minipage}} \mbox{\begin{minipage}{196.079pt}\centering\lxAddClass{ltx_flex_cell}\includegraphics[width=196.079pt,alt={A lower decision threshold increases false positives and reduces false negatives.}]{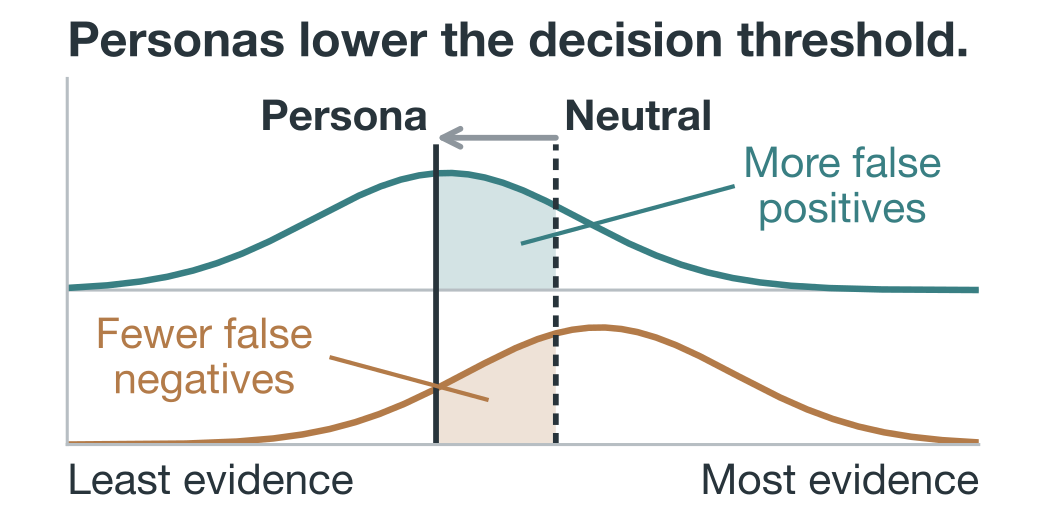}\end{minipage}}
\par\medskip
\guideheading{2}{Personal History}{How should a user's rating history be used for personalized prediction?}
\begin{tabularx}{\linewidth}{Xl}\toprule
{\guidelinetitle{G4: Use past ratings to correct predicted rating levels.}
\guidelinefinding{Individuals can fall at different points along a spectrum and will not resemble the average user~\cite{salminen2020ethics}. Where available, their own history can help correct predictions to \revdel{closer}\revadd{more closely} reflect how they rate.}
} & \hyperref[exp:3]{E3}\\
{\guidelinetitle{G5: Consider few-shot prompting when rating accuracy is the priority on text tasks, but weigh the risk of increased ranking error.}
\guidelinefinding{\revdel{On text tasks, prompting with 12 past item--rating pairs produced lower rating error than numerically correcting predicted rating levels.}\revadd{On text tasks, 12-shot prompting predicted ratings better than non-LLM predictors with the same history. Compared with neutral prompting, it reduced rating error but \textit{increased ranking error} at all history lengths.}\revtag{R3}}
} & \hyperref[exp:3]{E3}\\
{\guidelinetitle{G6: Avoid assuming personal history improves prediction of a person's ranking preferences.}
\guidelinefinding{LLMs can learn how a person \textit{usually} rates in general, but struggle to understand which \textit{particular} items matter to them.}
} & \hyperref[exp:3]{E3}, \hyperref[exp:4]{E4}\\
{\guidelinetitle{G7: Avoid inferring \revdel{rationale}\revadd{rationales} of history ratings using LLMs to predict new items.}
\guidelinefinding{Using model-generated explanations risks replacing a person's perspective with assumptions~\cite{joshi2025rationalization}.
Adding generated explanations as additional context did not yield more accurate predictions.}
} & \hyperref[exp:4]{E4}\\
\bottomrule\end{tabularx}\par
\mbox{\begin{minipage}{196.079pt}\centering\lxAddClass{ltx_flex_cell}\includegraphics[width=196.079pt,alt={Rating error decreases with more personal history.}]{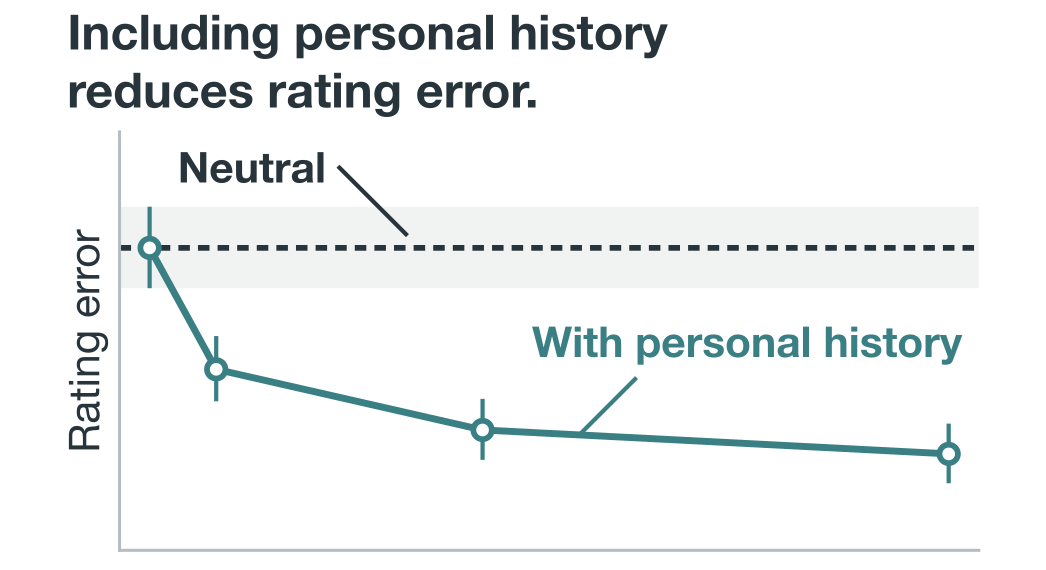}\end{minipage}} \mbox{\begin{minipage}{196.079pt}\centering\lxAddClass{ltx_flex_cell}\includegraphics[width=196.079pt,alt={More personal history does not reduce ranking error.}]{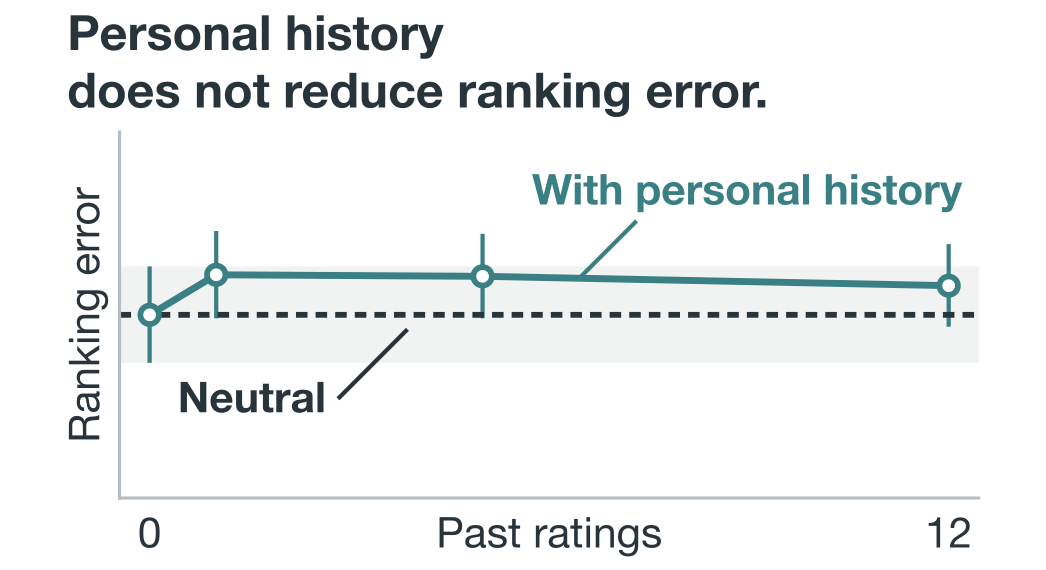}\end{minipage}}
\par\medskip
\guideheading{3}{Population Distributions}{How should LLMs be used to estimate the distribution of opinions?}
\begin{tabularx}{\linewidth}{Xl}\toprule
{\guidelinetitle{G8: Use observed human ratings to correct predicted population rating distributions.}
\guidelinefinding{Observed human responses provide an empirical reference for correcting biases in a model's estimated center and spread. \revadd{The benefit was consistent between text datasets but varied between image datasets.}\revtag{R1}}
} & \hyperref[exp:5]{E5}\\
{\guidelinetitle{G9: Avoid treating responses from an LLM-based panel as independent participants, even if they are generated with different personas.}
\guidelinefinding{A variety of persona descriptions is not the same as human participants. Simulated panels can support exploration, but their members should not substitute \revadd{for }human participants.}
} & \hyperref[exp:5]{E5}\\
{\guidelinetitle{G10: Avoid inferring disagreement from simulated \revdel{ratings}\revadd{rating} distributions.}
\guidelinefinding{Even though model-generated rating differences between groups may appear plausible, they may actually reflect a model's internal assumptions~\cite{wang2025flatten}. Predicted disagreement correlated poorly with variation within and between human groups.}
} & \hyperref[exp:6]{E6}\\
{\guidelinetitle{G11: Avoid using model rankings to model human ratings of text items.}
\guidelinefinding{Models can generate plausible rating values but rank text items differently from people.}
} & \hyperref[exp:6]{E6}\\
\bottomrule\end{tabularx}\par
\mbox{\begin{minipage}{196.079pt}\centering\lxAddClass{ltx_flex_cell}\includegraphics[width=196.079pt,alt={Calibration matches non-bimodal ratings more closely but misses the dip in bimodal ratings.}]{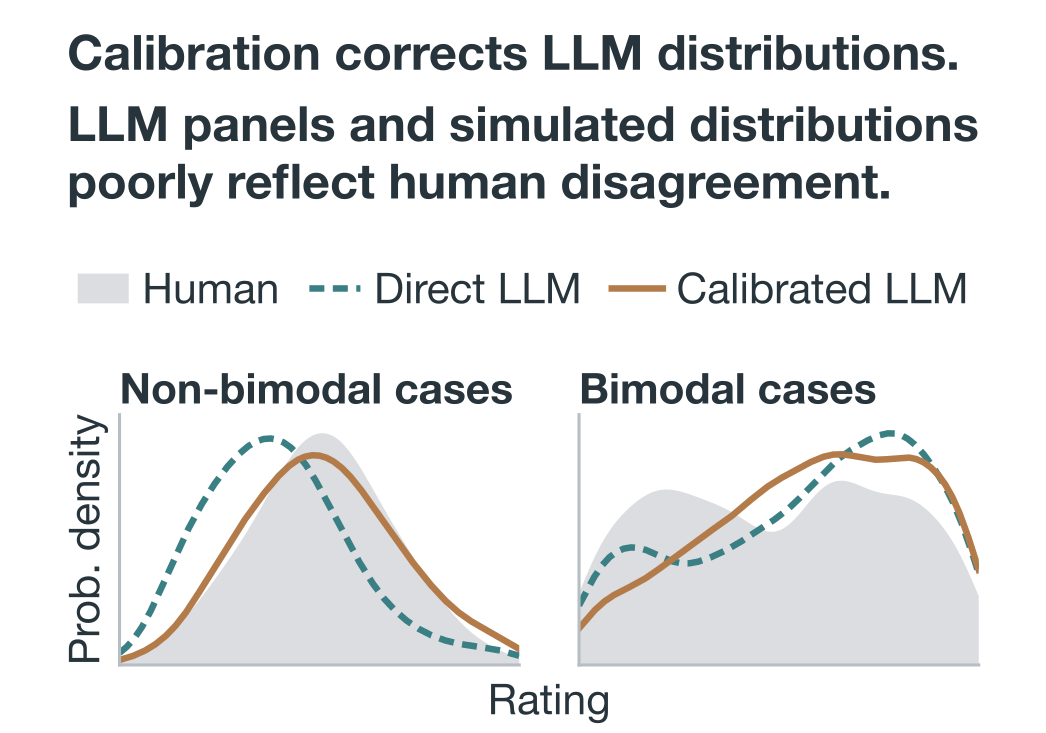}\end{minipage}} \mbox{\begin{minipage}{196.079pt}\centering\lxAddClass{ltx_flex_cell}\includegraphics[width=196.079pt,alt={The ten-member LLM panel underestimates disagreement when humans disagree strongly.}]{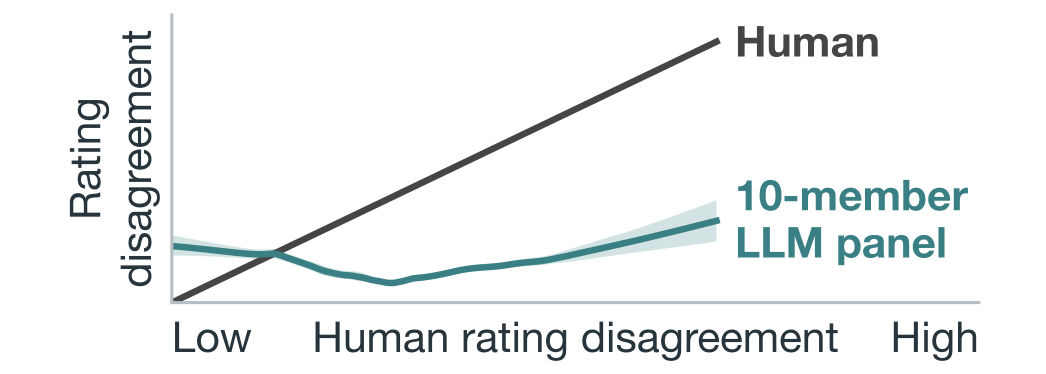}\end{minipage}}
\par\medskip
\else
\begin{tblr}{
  width=\textwidth, colspec={X[l] l Q[c,wd=\guideplotwidth]},
  cells={valign=t}, vspan=even, colsep=4pt, rowsep=2.5pt,
  column{1}={leftsep=6pt}, column{2}={font=\footnotesize,rightsep=11pt},
  column{3}={leftsep=0pt,rightsep=0pt},
  vline{1,Z}={0.035em,black!35},
  vline{3}={2-4,6-9,11-14}{0.035em,black!35},
  row{1,5,10}={bg=guidepanel,rowsep=3.5pt},
  row{6-9,11-14}={rowsep=5.75pt},
  hline{1,2,5,6,10,11,Z}={0.035em,black!35},
  hline{3,4,7,8,9,12,13,14}={1-2}{0.035em,black!25}
}
\SetCell[c=3]{l} \guideheading{1}{Judgments}{How do persona framing and task relevance affect LLM judgment?} & & \\
{\guidelinetitle{G1: Use personas or relevant needs to support problem detection on user-dependent tasks.}
\guidelinefinding{Personas and relevant needs help models understand the context that may otherwise be overlooked~\cite{sun2025personal}. \revadd{The reduction in false negatives varied between datasets.}\revtag{R1}}
\guidelinenote{guidelinelabel}{PERSONA}{``You are a reader of Spanish who finds complex words difficult to understand.''}
\guidelinenote{guidelinelabel}{NEED}{``Text written in plain, simple language that avoids complex words.''}
} & \hyperref[exp:1]{E1}, \hyperref[exp:2]{E2} & \SetCell[r=3]{c,m} \guideplots{\includegraphics[width=\guideplotwidth]{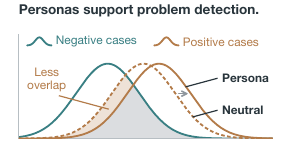}}{\includegraphics[width=\guideplotwidth]{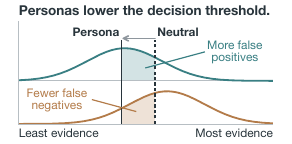}} \\
{\guidelinetitle{G2: Expect more false positives when using persona or need-based prompting.}
\guidelinefinding{Feedback generated using personas or needs can be a starting point for manual investigation. Review flagged items and anticipate more false positives.}
} & \hyperref[exp:1]{E1} & \\
{\guidelinetitle{G3: Avoid prompting with irrelevant needs.}
\guidelinefinding{Unrelated attributes can introduce assumptions or stereotypes about people. \revadd{The increase in error from irrelevant needs varies between datasets.}\revtag{R1}}
} & \hyperref[exp:1]{E1}, \hyperref[exp:2]{E2} & \\
\SetCell[c=3]{l} \guideheading{2}{Personal History}{How should a user's rating history be used for personalized prediction?} & & \\
{\guidelinetitle{G4: Use past ratings to correct predicted rating levels.}
\guidelinefinding{Individuals can fall at different points along a spectrum and will not resemble the average user~\cite{salminen2020ethics}. Where available, their own history can help correct predictions to \revdel{closer}\revadd{more closely} reflect how they rate.}
} & \hyperref[exp:3]{E3} & \SetCell[r=4]{c,m} \guideplots{\includegraphics[width=\guideplotwidth]{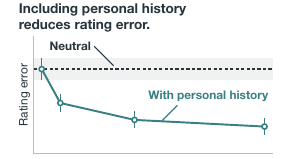}}{\includegraphics[width=\guideplotwidth]{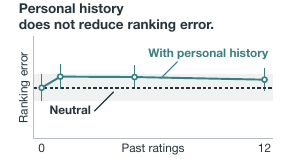}} \\
{\guidelinetitle{G5: Consider few-shot prompting when rating accuracy is the priority on text tasks, but weigh the risk of increased ranking error.}
\guidelinefinding{\revdel{On text tasks, prompting with 12 past item--rating pairs produced lower rating error than numerically correcting predicted rating levels.}\revadd{On text tasks, 12-shot prompting predicted ratings better than non-LLM predictors with the same history. Compared with neutral prompting, it reduced rating error but \textit{increased ranking error} at all history lengths.}\revtag{R3}}
} & \hyperref[exp:3]{E3} & \\
{\guidelinetitle{G6: Avoid assuming personal history improves prediction of a person's ranking preferences.}
\guidelinefinding{LLMs can learn how a person \textit{usually} rates in general, but struggle to understand which \textit{particular} items matter to them.}
} & \hyperref[exp:3]{E3}, \hyperref[exp:4]{E4} & \\
{\guidelinetitle{G7: Avoid inferring \revdel{rationale}\revadd{rationales} of history ratings using LLMs to predict new items.}
\guidelinefinding{Using model-generated explanations risks replacing a person's perspective with assumptions~\cite{joshi2025rationalization}.
Adding generated explanations as additional context did not yield more accurate predictions.}
} & \hyperref[exp:4]{E4} & \\
\SetCell[c=3]{l} \guideheading{3}{Population Distributions}{How should LLMs be used to estimate the distribution of opinions?} & & \\
{\guidelinetitle{G8: Use observed human ratings to correct predicted population rating distributions.}
\guidelinefinding{Observed human responses provide an empirical reference for correcting biases in a model's estimated center and spread. \revadd{The benefit was consistent between text datasets but varied between image datasets.}\revtag{R1}}
} & \hyperref[exp:5]{E5} & \SetCell[r=4]{c,m} \guideplots{\includegraphics[width=\guideplotwidth]{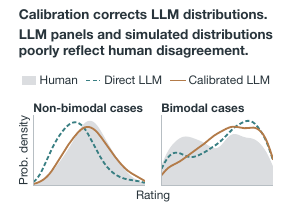}}{\includegraphics[width=\guideplotwidth]{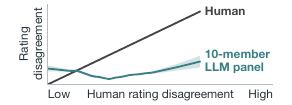}} \\
{\guidelinetitle{G9: Avoid treating responses from an LLM-based panel as independent participants, even if they are generated with different personas.}
\guidelinefinding{A variety of persona descriptions is not the same as human participants. Simulated panels can support exploration, but their members should not substitute \revadd{for }human participants.}
} & \hyperref[exp:5]{E5} & \\
{\guidelinetitle{G10: Avoid inferring disagreement from simulated \revdel{ratings}\revadd{rating} distributions.}
\guidelinefinding{Even though model-generated rating differences between groups may appear plausible, they may actually reflect a model's internal assumptions~\cite{wang2025flatten}. Predicted disagreement correlated poorly with variation within and between human groups.}
} & \hyperref[exp:6]{E6} & \\
{\guidelinetitle{G11: Avoid using model rankings to model human ratings of text items.}
\guidelinefinding{Models can generate plausible rating values but rank text items differently from people.}
} & \hyperref[exp:6]{E6} & \\
\end{tblr}
\fi\par
\end{table*}
\endgroup

\revdel{In this paper, we}We systematically evaluate how current LLM-based personas can represent and misrepresent human judgments.
We surveyed HCI and AI research to identify 27 open datasets containing eligible human-centered tasks.
We then used these human responses as behavioral benchmarks for evaluating LLM-based persona methods across current models.
\revdel{LLM personas support a wide range of applications, including interaction, simulation, and personalization~\cite{amin2026creating}.}
\revdel{We focus on}\revadd{Motivated by the three forms of personas, we investigate} three tasks that\revdel{ underlie these applications, are relevant to HCI theory, and} can be directly validated against human data: \textit{judgments}, \textit{individual prediction}, and \textit{group estimation}.
We organize our experiments around three corresponding questions to examine LLM-based personas and related techniques for human prediction: (1)~when to use persona-based prompting, (2)~how to utilize a person's history, and (3)~how to estimate a group's distribution of opinions.
From these experiments, we distill 11 guidelines for using and interpreting LLM personas, presented in Table~\ref{tab:guidelines-summary}.\footnote{An interactive version of the guidelines is available at \url{https://llm-persona.github.io/}.}

Across 27 datasets, we tested eight LLMs with more than 350,000 model calls, supported by 3,916 unique items and over 650,000 unique human ratings and responses.
Our results offer four insights:

\begin{enumerate}
    \item Richer contexts, such as persona descriptions and relevant needs, offer limited accuracy improvements but shift decision thresholds, leading models to both flag more real problems (G1) and produce more false positives (G2). Including irrelevant needs may introduce additional errors (G3).
    \item Adding generated explanations (G7) or more simulated personas (G9) does not consistently improve predictions. 
    \item Predictions that align with aggregate ratings or aggregate distributions do not necessarily capture human differences, including disagreement within populations and differences between groups (G10).
    \item Human observations can anchor model predictions, improving both individual rating (G4, G5) and population distribution estimates (G8), although neither improves model predictions on rankings (G6). More broadly, model rankings of text items show weak agreement with human rankings (G11).
\end{enumerate}

The main research contributions of this work are a systematic evaluation of persona-based techniques across 27 human-centered datasets and 11 guidelines grounded in the resulting evidence.
We intend for guidelines to provide researchers and practitioners with a practical basis for choosing what user information to supply, for interpreting model outputs, and for determining when human observations are needed.
Our work encourages practitioners to reflect on whether persona-based predictions meaningfully contribute to understanding users and informing design.

\section{Background and Related Work}
\label{sec:background-related-work}

A longstanding concern in HCI is how faithfully personas represent users and how effectively they inform design.
Personas can encode designers' assumptions and stereotypes~\cite{marsden2016stereotypes} and are difficult to verify or falsify~\cite{chapman2006personas}.
In practice, Matthews et al. found that practitioners used personas primarily for communication instead of design, and cautioned that personas cannot replace immersion in actual user data~\cite{matthews2012personas}.
Data-driven persona methods have sought to address some of these limitations using survey data and statistical analysis~\cite{mcginn2008datadriven}, as well as interaction and behavioral data from product use~\cite{zhang2016datadriven}.
However, this line of work introduces its own challenges, including algorithmic bias, superficiality, the problem of aggregation, and eliminating diversity~\cite{salminen2021harmful}.

LLMs further extend how personas can be used.
A recent review identifies simulation, interaction, and personalization as major uses of generative AI personas~\cite{amin2026creating}.
More broadly in HCI, LLMs have been studied as simulated users and participants~\cite{pang2025llmification}.
To understand effects and limitations of these techniques, we review prior work on
(1)~the effects of persona information on model judgments, (2)~personalization from behavioral history, and (3)~the use of LLMs to simulate human response distributions.

\subsection{Persona Information in LLM Judgments}
\label{subsec:persona-information}

Persona information is often supplied to shape an LLM's judgment about an artifact or task.
LLM-based systems use these representations to support feedback~\cite{benharrak2024writer}, sensemaking~\cite{choi2025proxona}, ideation~\cite{choi2025proxona,liu2025personaflow}, simulation~\cite{xiang2024simuser}, and consideration of diverse user needs~\cite{sun2025personal}.
These applications raise two evaluation issues: the effect of persona relevance on judgment accuracy and the effect of persona information on model decisions.

\subsubsection{Task Relevance and Performance}

Prior work identified mixed effects of persona prompting on task performance.
Zheng et al. assigned social roles to models answering factual questions and found no reliable advantage, although some roles helped on particular questions~\cite{zheng2024helpful}.
Beck et al. found that sociodemographic prompting often changed outputs, but the changes did not consistently improve performance across models, datasets, or prompt formulations~\cite{beck2024sensitivity}.
Luz de Araujo et al. reported that expert personas usually produced positive or \revdel{non-significant}\revadd{nonsignificant} effects, while irrelevant attributes could cause large performance drops~\cite{luzdearaujo2025principled}.
Mukherjee et al. found \revdel{response}\revadd{that responses} varied under cultural and non-cultural cues on culturally sensitive and neutral benchmarks, but some of this variation could be a placebo effect of prompt perturbation~\cite{mukherjee2024cultural}.

\subsubsection{Decision Behavior and Error Trade-offs}

LLM-based persona judgments can differ from human judgments in which problems they surface.
SimUser produced usability feedback with varying overlap with human feedback, and the authors note that additional generated issues may provide useful insights but can also add clutter that obscures real problems~\cite{xiang2024simuser}.
In GenderMag-based usability testing, Geuenich et al. found persona-conditioned LLM agents had high precision and lower recall, identified different problems than humans, and differed from humans in severity ratings~\cite{geuenich2026ai}.
Plaza-del-Arco et al. found that some sociodemographic personas increased false refusals, with effects varying by model and task~\cite{plazadelarco2025false}.
In hate-speech detection, recent studies found that persona prompts can shift the balance between false positives and false negatives~\cite{gajewska2026algorithmic,selvaganapathy2026confident}.
Yang et al. additionally found a tendency to over-flag harmful content across personas, indicating that directional error patterns can also arise from the underlying model~\cite{yang2026persona}.

\subsection{Personalization from Individual History}
\label{subsec:rating-history}

A user's history can reveal preferences that are not fully captured by persona descriptions.
Both prompting and training-based methods have been proposed to incorporate such histories, but training-based methods~\cite{li2024personalizedrlhf,tan2024democratizing,salemi2025retrievalpeft} typically require larger datasets about each user, and we therefore consider them beyond the scope of this review.
Within prompting techniques, a person's history can be used through retrieval or via generated text from records.

\subsubsection{History \texorpdfstring{\protect\revdel{retrieval.}\protect\revadd{Retrieval}}{Retrieval}}
On the OpinionQA dataset, relevant past opinions improved prediction over persona prompting~\cite{hwang2023opinions}.
Similarly, LaMP reported improvements from retrieving user history on personalized classification and generation tasks~\cite{salemi2024lamp}.
Memolet lets users specify which memories to reuse and how to use them~\cite{yen2024memolet}.
In notification timing, providing users' previous ratings led to the strongest improvement among the tested modeling approaches~\cite{lingler2026notification}.

\subsubsection{Converting \texorpdfstring{\protect\revdel{history into text.}\protect\revadd{History into Text}}{History into Text}}
Another type of method translates a user's history into a natural-language description.
In profile generation, a long history is described as text, either for the user as a whole or in relation to the current input~\cite{zhang2024guided,tang2024stepback,
zhou2024languageprofiles}.
More relevant to our examination, other methods generate textual representations from observations in the history.
General User Models construct propositions from computer usage observations to support inferences and user assistance~\cite{shaikh2025generalusermodels}.
PB\&J\revadd{ (Psychology of Behavior and Judgments)} generates ``potential rationales''
for prior judgments and improves prediction, although they may not reflect a user's actual reasoning~\cite{joshi2025rationalization}.
DPL\revadd{ (Difference-aware Personalization Learning)}\revnote{R1 (minor): PB\&J and DPL spelled out.} uses inter-user comparative
analysis to extract task-relevant differences as
preference context and outperforms retrieval and summarization
baselines~\cite{qiu2025unique}.

\subsection{LLMs for Estimating Group Opinions}
\label{subsec:group-opinions}

A key challenge for data-driven \revdel{persona}\revadd{personas} is the problem of aggregation and averaging: a user representation hides the unique aspects of each individual~\cite{chapman2006personas,chapman2008quantitative} and only focuses on the ``average'' characteristics~\cite{salminen2020ethics}.
LLM-based work has approached this problem through a few strategies: aggregating responses from a panel of simulated personas, eliciting a distribution directly, and combining model estimates with human ratings.
Recent systems demonstrate that multiple personas can aid design exploration or audience-oriented feedback~\cite{choi2025proxona,liu2025personaflow,shin2025postermate,ashkinaze2025plurals}, although their evaluations provided limited evidence about how closely the resulting personas correspond to human response distributions.

\subsubsection{Synthetic Persona Panels}

Synthetic persona panels show partial correspondence with human responses, but agreement varies by task, information, and distributional property.
For example, in SimUser, agents' similarity to human usability feedback varied from 35.7\% to 100\% across groups and issue categories~\cite{xiang2024simuser}. 
Geuenich et al. also found synthetic personas' misalignment in gender and issue severity~\cite{geuenich2026ai}.
Across survey and behavioral studies, persona panels showed agreement with some survey data~\cite{argyle2023one}, but can unrealistically exceed human performance~\cite{aher2023simulate}, \revadd{and }substantially misalign with different demographic groups~\cite{santurkar2023opinions}.
Persona responses are also found to flatten variations within groups~\cite{wang2025flatten}.
Much like data-driven personas, synthetic LLM-based personas may predict central tendencies, but they provide ineffective predictions of the structure of human disagreement.

\subsubsection{Distribution Elicitation and Human Correction}

Meister et al. found that directly elicited distributions generally matched human distributions better than repeated simulation, although results varied by question domain, steering method, and expression method~\cite{meister2025distributional}.
When human responses are available, model estimates can also be corrected against these data.
Across two U.S. panel surveys, Krsteski et al. found large and inconsistent errors in population means estimated from synthetic responses, while rectification with human responses reduced those errors to about 5\%~\cite{krsteski-etal-2026-valid}.
But these improvements are not consistent for every subgroup.

\subsection{Guidelines in HCI}
HCI guidelines provide practical design and evaluation strategies for researchers and practitioners.
Examples include Nielsen's ten usability heuristics~\cite{nielsen1990heuristic}, Wobbrock et al.'s seven ability-based design principles~\cite{wobbrock2011ability}, Mitchell et al.'s ability heuristics for inspecting accessibility experiences~\cite{mitchell2026ability}, and Amershi et al.'s human-AI interaction guidelines~\cite{amershi2019guidelines}.
Our work is informed by these efforts to translate human-centered principles into practical guidance
and their attention to differences in people's abilities, needs, and experiences.
Through experiments on persona-based evaluation, we examine whether the predictions generated by various persona techniques align with human responses, then synthesize the findings into practical guidelines.

\section{Research Questions}
\label{sec:research-questions}

\noindent The related work motivates three research questions about persona-based judgments, individual prediction, and group estimation.

\par\addvspace{.5\baselineskip plus 2pt minus .2pt}
\noindent\textbf{RQ1.} Prior work has shown that persona information can alter model judgments without a consistent effect (Section~\ref{subsec:persona-information}).
Its effect depends on the relevance of the supplied information, the task and model, and can result in asymmetric changes in error rates, making interpretation difficult.
This leads to our first research question:

\vspace{3pt}
\noindent\textit{How do persona framing and task relevance affect LLM judgment?}

\par\addvspace{.5\baselineskip plus 2pt minus .2pt}
\noindent\textbf{RQ2.} While user history can support personalization, prior work has identified various limitations (Section~\ref{subsec:rating-history}).
Works on history retrieval found that irrelevant opinions could impair prediction~\cite{hwang2023opinions} and the technique's performance varied across tasks and retrieval methods~\cite{salemi2024lamp}.
Textual representations can omit useful information in the raw history~\cite{zhang2024guided,zhou2024languageprofiles}, increase bias by fabricating reasons~\cite{joshi2025rationalization}, and \revdel{its}\revadd{their} benefits can also be task-specific~\cite{qiu2025unique}.
These findings leave open how rating history should be represented for prediction.
This leads to our second research question:

\vspace{3pt}
\noindent\textit{How should a user's rating history be used for personalized prediction?}

\par\addvspace{.5\baselineskip plus 2pt minus .2pt}
\noindent\textbf{RQ3.} Because the group-opinion estimation approaches have generally been evaluated in different settings and against different targets, it is difficult to compare their performance directly, especially for estimating response distribution and how much people disagree (Section~\ref{subsec:group-opinions}).
Choosing which method to use also depends on the task and available evidence.
This leads to our third research question:

\vspace{3pt}
\noindent\textit{How should LLMs be used to estimate the distribution of opinions?}

\section{Dataset Survey}
\label{sec:dataset-survey}

To answer the three RQs, we used a structured dataset survey to identify publicly available human-centered datasets within the domains of user interface design, usability, and accessibility.
We use PRISMA-ScR as methodology guidance for conducting the survey~\cite{tricco2018prismascr} and follow recent HCI survey practices~\cite{dai2026moves,benitosantos2026chasing,reynoldscuellar2026reflection}.
However, our procedure is not a formal scoping review because our goal is to identify usable datasets, not literature synthesis.

\subsection{Survey Scope and Information Sources}
\label{subsec:survey-scope}

We searched for datasets from papers that contain either human judgments about an interface or artifact, or a verifiable objective answer that should not depend on persona information.
We searched four academic databases: ACM Digital Library, IEEE Xplore, Web of Science, and the ACL Anthology.
The search covered work published from January 2018 through June 2026, and the final database searches were run on 4 June 2026.
We also used OpenAlex keyword searches and forward and backward citation searches from 23 seed papers selected based on the authors' expertise to include topics in accessibility, usability, interfaces, and design.
Not all seed papers included valid datasets, but they provided a range of relevant topics.

\subsection{Search Strategy and Eligibility}
\label{subsec:search-strategy}

Our search strategy combined three groups of terms: (1) terms for a data resource, (2) terms for the artifact or application domain, and (3) terms for an evaluation or judgment task.
We joined related terms within each group with OR, joined groups with AND, and adapted the syntax to each database.
We also verified whether the search vocabulary could recover datasets from the seed set.
Appendix~\ref{app:search} provides the exact queries, screening rules, and exclusion reasons.

The authors reviewed a 100-paper subset of initial query results and discussed to reach the following selection criteria:

\begin{itemize}
    \item[C1] The title or abstract must indicate that the work concerns a dataset involving an interface or interface content.
    \item[C2] The work must publish an actual dataset.
    \item[C3] The dataset must be publicly available for reproduction without barriers (e.g., no need to send a request).
    \item[C4] The dataset must contain an artifact inspectable via vision or text, such as a web page, image, or text document.
    \item[C5] The dataset must include human-centered data that either contain \textit{human responses} (e.g., whether an artifact was acceptable or problematic, how users rated an interface) or \textit{objective answers} that should not depend on persona information (e.g., task success, whether an accessibility error exists).
    \item[C6] The data must be presented in or can be directly converted to categorical or ordinal types.
\end{itemize}


\subsection{Dataset Search Results}
\label{subsec:eligibility}

The four database searches returned 3,162 records: 1,462 from ACM DL, 276 from IEEE Xplore, 621 from Web of Science, and 803 from the ACL Anthology, with a total of 3,162 records.
OpenAlex added 5,042 records, bringing the total to 8,204.
Rule-based filtering and de-duplication across all sources left 5,123 records.
We used \revdel{an LLM}\revadd{Claude Sonnet 4.6} to screen titles and abstracts and filtered the set to 392 records (C1).\revnote{R1 (minor): names the LLM used for screening.}
The authors checked \revadd{that }52 known positive cases\footnote{The known positive cases include the 23 seed papers and an additional 29 datasets known to the authors.} were retained by the LLM and additionally inspected that 50 items rejected by the LLM were all true negatives.
From these 392 papers, we manually verified whether each paper mentioned a released dataset (C2) and retained 99 records.
De-duplicating dataset references (e.g., two papers mentioned the same dataset) left 91 candidates.
We then attempted to download the datasets (C3) and verified that they contained vision or text-based (C4), human-centered data (C5) in eligible data types (C6).
Title and abstract screening ended on 12 June 2026, and dataset assessment on 15 June 2026.
In the end, we downloaded and inspected 42 datasets and 27 were determined eligible for experiments, described in Appendix~\ref{app:data-characteristics}.

\subsection{Data Sampling}

From these 27 datasets, we sampled items by dataset to support a pre-determined power level for each RQ's planned experiments.
Sample-size planning targeted 80\% power for proportion-style contrasts of a \revadd{change of }10 percentage points\revdel{ change} and \revadd{a }95\% margin of error of 0.10 for correlation and coverage estimates.
The proportion inputs specified baseline error rates and the differences to detect, the correlation input supported planning the precision of estimated associations, and the coverage input specified how often a predicted rating interval was expected to contain a human response.
We also required (1) available task materials, (2) available human references, and (3) sufficient history linked to participants based on the particular experiment requirements.
We iteratively sampled each dataset until we met our power target, until we reached a pre-determined budget of 15,000 LLM calls per model per RQ, or until eligible items and human responses were fully included.

\newsavebox{\dataselectionoverviewbox}
\begin{table}[ht]
\centering
\small
\caption{Unique data item and model request counts.}
\label{tab:data-selection-overview}
\iflatexml
\begin{tabular}{lrrrr}\toprule
Scope & Datasets & Unique items & Reference responses & Model calls \\
\midrule
RQ1 & 18 & 1,843 & 2,224 & 104,656 \\
RQ2 & 8 & 1,450 & 2,010 & 164,224 \\
RQ3 & 11 & 1,062 & 654,079 & 89,949 \\
Total\textsuperscript{\dag} & 27 & 3,916 & 657,619 & 358,829 \\
\bottomrule\end{tabular}
\par\smallskip
\parbox{\linewidth}{\raggedright\footnotesize\textsuperscript{\dag} Total counts are unique counts. Some datasets and items are re-used across RQs.\revtag{R1, R3}}

\else
\begin{lrbox}{\dataselectionoverviewbox}
\begin{tblr}{colspec={l r r r r},cells={valign=m},colsep=5pt,rowsep=2pt,column{1}={leftsep=0pt},column{Z}={rightsep=0pt},hline{1,Z}={0.08em},hline{2,5}={0.05em}}
Scope & Datasets & Unique items & Reference responses & Model calls \\
RQ1 & 18 & 1,843 & 2,224 & 104,656 \\
RQ2 & 8 & 1,450 & 2,010 & 164,224 \\
RQ3 & 11 & 1,062 & 654,079 & 89,949 \\
Total\textsuperscript{\dag} & 27 & 3,916 & 657,619 & 358,829 \\
\end{tblr}
\end{lrbox}
\usebox{\dataselectionoverviewbox}
\par\smallskip
\parbox{\wd\dataselectionoverviewbox}{\raggedright\footnotesize\textsuperscript{\dag} Total counts are unique counts. Some datasets and items are re-used across RQs.\revtag{R1, R3}}

\fi
\end{table}

\begin{figure*}[ht]
\centering
\iflatexml
\begin{minipage}{600.000pt}\centering\lxAddClass{ltx_flex_cell}\includegraphics[width=600.000pt]{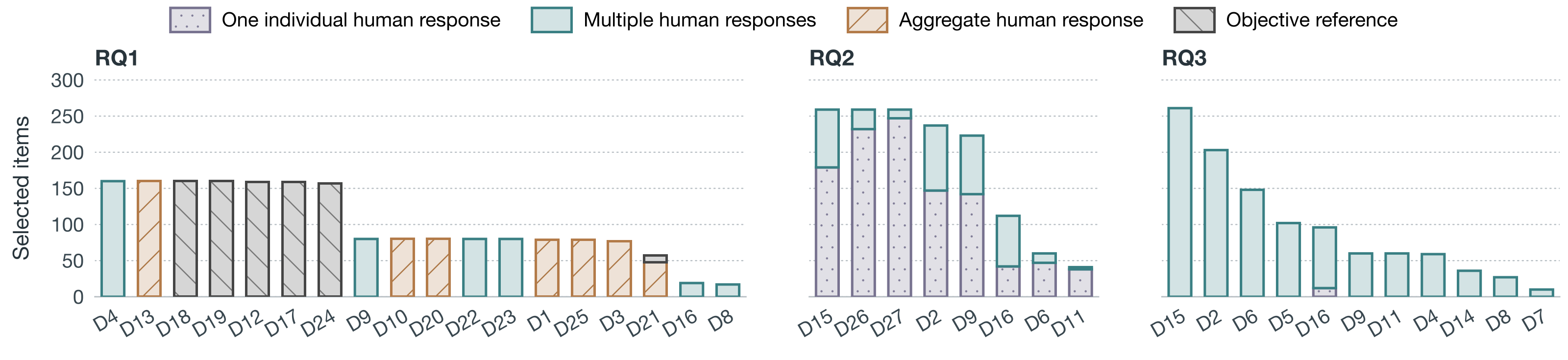}\end{minipage}
\else
\includegraphics[width=0.95\textwidth]{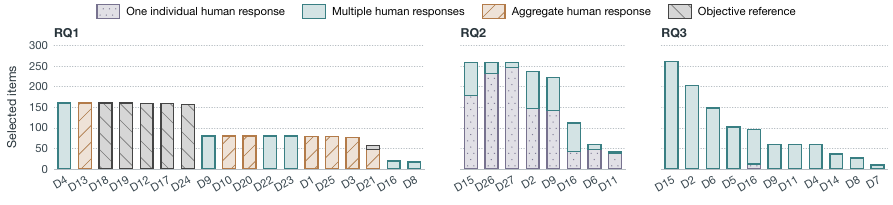}
\fi
\caption{Number of selected items per dataset in RQ1--RQ3.}
\Description{Three stacked bar panels show 18 datasets in RQ1, eight in RQ2, and 11 in RQ3. Small filled dots indicate one individual human response, blank fills indicate multiple human responses, and opposite diagonal lines distinguish aggregate or label-only references from objective references.}
\label{fig:selected-items-by-dataset}
\end{figure*}

In total, we selected 3,916 unique items with 657,619 reference responses from humans or objective references (see Table~\ref{tab:data-selection-overview}).
We also included 603 items with aggregate human values and 804 items with objective reference answers in RQ1.
We included 17--160 ($M=102$, $SD=50$) unique items per dataset in RQ1, 41--259 ($M=181$, $SD=$\,\revdel{89}\revadd{94}) in RQ2\revnote{R1, R3: RQ2 SD corrected from the figure's own values.}, and 10--261 ($M=97$, $SD=78$) in RQ3.
Pooled across sampled datasets, all experimental contrasts in RQ1 exceeded the 80\% power for detecting a \revadd{change of }10 percentage points\revdel{ change}.
All but one contrast in RQ2 and RQ3 had \revadd{a }95\% margin of error of less than 0.10.
The exception is the within-group rating correlation in RQ3 ($MoE=0.182$) due to data limitations.
Figure~\ref{fig:selected-items-by-dataset}\revnote{R1, R3: Updated Figure 1 to include all 27 datasets.} shows an overview of selected item counts for each dataset within each RQ.
In total, these resulted in 358,829 total model calls, excluding less than 0.5\% failures and retry attempts.



\section{Method}
\label{sec:experiments-method}

The goal of our experiments is to understand the effectiveness of common techniques proposed to improve LLM-based evaluation on human-centered tasks and answer the three research questions.
In doing so, we also aim to replicate findings in relevant domains (e.g., NLP).
In this section, we describe the common experiment setup, statistical methods, and how guidelines are derived.

\subsection{Experiment Setup}
We ran the experiments with eight commonly used LLMs, including six closed-source multimodal models: Gemini 3.5 Flash-Lite, Gemini 3.6 Flash, Claude Sonnet 5, Grok 4.1 Fast Reasoning, GPT-5.6 Terra, GPT-5.6 Luna; and
two open-weight text-only models: DeepSeek V3.2 and Qwen3 Next 80B Thinking.
\subsubsection{Settings}
We ran all models through APIs provided by OpenAI (for GPT-5.6 Terra and Luna) and Google Cloud (for the other models).
We used default reasoning levels and requested temperature 1.0.
When handling inputs, any image that was too large was downsampled to fit API constraints.
We provide the prompt templates and results for all experiments in the supplementary material.
\revadd{All models were queried between 26 July and 11 September 2026.}\label{sec:setup-dates}\revnote{R2 (point 1): model call query dates.}
\revdel{For each experiment, we created two equivalent phrasings in each prompt template, and averaged their results before any statistical tests. [Footnote: Except in E5, where we only used one prompting template due to the large number of LLM calls needed to compute the 10-member panels.]}
\subsubsection{Prompt Phrasings}
\revadd{For each experiment except E5, we wrote each prompt template in two phrasings and averaged results across them before testing. 
E5 used one phrasing because of the large number of LLM calls needed to compute the 10-member panels.
Effects did not significantly differ between phrasings in 271 of 273 tests, with Holm correction within each experiment. Two tests differed in magnitude but not direction. We describe detailed results in Appendix~\ref{app:phrasing}.}

\subsection{Statistical Analysis}

Most of our experiments focus on paired difference (e.g., whether one method outperforms another on the same task) and correlation (e.g., how well does a method predict user rankings).
In our data analysis, we use three main types of tests: paired permutation tests, permutation tests of Spearman correlations, and bootstrap tests with calibration refitting.
We correct multiple comparisons using the Holm--Bonferroni method~\cite{holm1979sequential}. We used two-sided tests with $\alpha=.05$.\footnote{Correction families are defined separately for \revdel{the }each analysis question.}
\revadd{We chose permutation tests because our outcomes (e.g., error rates, ordinal ratings, rank correlations) are bounded and often skewed, and permutation tests do not require a normal distribution.}\revnote{Meta-review (1): rationale for the statistical tests.}

\begin{revblock}
We treat \textit{items} as the independent units in E1, E2, E5, and E6, and \textit{people} as the independent units in E3 and E4.
All model calls for a unit are averaged before testing.
We additionally test whether effects vary between datasets.\revnote{Meta-review (1), R1: unit of inference and handling of repeated calls.}
\end{revblock}

\subsubsection{Paired \texorpdfstring{\protect\revdel{permutation tests}\protect\revadd{Permutation Tests}}{Permutation Tests} (RQ1--RQ3).}
We compare evaluated methods using paired permutation tests~\cite{winkler2014permutation},
randomly swapping method labels within each pair and recomputing the test statistic.
For mean differences, we randomly flip the signs of the paired differences.
We perform $B=19,999$ permutations and calculate $p=(b+1)/(B+1)$,
where $b$ is the number of permutations yielding a test statistic at least
as extreme as the observed statistic~\cite{phipson2010permutation}.
We apply these tests to judgment errors in RQ1, rating error and ordering in RQ2,
and method comparisons in RQ3 that do not involve calibration refitting.

\subsubsection{Permutation \texorpdfstring{\protect\revdel{tests}\protect\revadd{Tests}}{Tests} of Spearman \texorpdfstring{\protect\revdel{correlations}\protect\revadd{Correlations}}{Correlations} (RQ3).}
We assess the statistical significance of Spearman's rank correlations
between predicted and human ratings using permutation tests~\cite{winkler2014permutation}.
We randomly permute one set of observations and recalculate Spearman's $\rho$,
using the same number of permutations and procedure for calculating $p$-values as above.

\subsubsection{Bootstrap \texorpdfstring{\protect\revdel{tests}\protect\revadd{Tests}}{Tests} with \texorpdfstring{\protect\revdel{calibration refitting}\protect\revadd{Calibration Refitting}}{Calibration Refitting} (RQ3).}
For comparisons involving calibration, we use paired bootstrap tests,
sampling items with replacement within each dataset~\cite{efron1986bootstrap}.
For each of the 1,999 bootstrap samples, we repeat the calibration and
evaluation procedure over 200 splits, drawing new human ratings and
refitting the calibration parameters for each split.
We compute approximate two-sided $p$-values from the bootstrap distribution
of RPS differences recentered under the null hypothesis~\cite{riezler2005some}.

\begin{revblock}
\subsubsection{Summaries across Datasets}
\label{sec:cross-dataset}
To show whether effects are consistent across datasets, we estimated each contrast within each dataset and combined the estimates with a random-effects meta analysis~\cite{viechtbauer2005bias}.
We report the pooled effect and the share of variation between datasets beyond sampling error ($I^2$).
We describe the method in Appendix~\ref{app:meta} and provide the pooled effects for all contrasts in Tables~S2--S4 of the supplementary material.
\revnote{Meta-review (1), R1: dataset-level pooled effects and heterogeneity.}
\end{revblock}

\begin{revblock}
\subsection{Deriving Guidelines}
\label{sec:results-to-guidelines}
We derived each guideline from the results of one or more experiments (Table~\ref{tab:guidelines-summary}).
Guidelines that recommend a method (G1, G4, G5, G8) are based on statistically significant improvements.
Guidelines that caution against a method or interpretation are based on a significant increase in errors (G2, G3), on the absence of a significant improvement (G6, G7, G9), or on weak correlations with human ratings (G10, G11).
When we estimated each contrast separately for each model, no effect in the opposite direction of a guideline was significant after Holm correction. We provide the results for each model in Table~S5 of the supplementary material.\revnote{R2 (point 5): results for each model.}
\end{revblock}

\section{RQ1: Persona Information in Judgments}
\label{rq1}

\textit{How do persona framing and task relevance affect LLM judgment?}

\subsection{Procedure}
To answer this question, we compare four prompting conditions: persona prompting, need-based prompting (relevant and irrelevant), and neutral prompting.
In all conditions, the model is given a task (e.g.,
\textit{``Judge whether this table implementation has an accessibility problem for assistive-technology users.''}).
In \textit{persona prompting}, the model is given a persona (e.g.,
\textit{``You are a blind person who uses a screen reader to navigate web tables.''}).
In \textit{need-based prompting}, the model is given a description of a need that is either \textit{relevant} or \textit{irrelevant} to the task (e.g.,
\textit{``This user needs: tables that are correctly structured for screen reader navigation.''}).
The relevant needs are directly derived from the dataset's requirements, while irrelevant needs are from another dataset in a different area (e.g., not both about screen reader accessibility).

We conducted two experiments to explore whether these conditions result in different model judgments for user-dependent tasks and for user-independent tasks.
In a \textit{user-dependent} task, the judgment depends on a user's needs or perspective (e.g., \textit{``How good is the description for overall nonvisual accessibility?''})~\cite{dsKreiss}.
In a \textit{user-independent} task, the reference answer depends only on the specified task or interface (e.g., identifying the interface element into which ``Disneyland'' should be entered during a search)~\cite{dsMind2Web}.

Table~\ref{tab:datasets-rq1} maps the datasets to the experiments and shows the number of items selected and LLM calls used.
We used two prompt phrasings for each prompting condition per model.
For image-based tasks, we excluded the two text-only models.
For each item tested, we ran 4 prompting conditions $\times$ 2 phrasings $\times$ 8 or 6 models $=$ 64 or 48 LLM calls.

\begin{table*}[h]
  \centering
  \small
\caption{Datasets used for RQ1 experiments.}\label{tab:datasets-rq1}
\small\setlength{\tabcolsep}{4pt}\renewcommand{\arraystretch}{1.2}
\iflatexml
\begin{tabular}{llp{.42\textwidth}lrrr}\toprule
Scope & Exp. & Datasets & Modality & $n$ & Calls & Models \\
\midrule
\multirow{2}{*}{User-dependent} & \multirow{2}{*}{E1} & Ads-Inaccessibility~\cite{dsAds}, AUTALIC~\cite{dsAutalic}, Dark Patterns~\cite{dsDarkPatterns}, EASIER~\cite{dsEasier}, Tabular Accessibility~\cite{dsTabular} & Text & 536 & 34\,304 & 8 \\
 &  & Alttext-ITStrained~\cite{dsAlttext}, ContextRef~\cite{dsContextRef}, CVD Figures~\cite{dsCVD}, Kreiss~\cite{dsKreiss}, SlideAudit~\cite{dsSlideAudit}, VizWiz-Captions~\cite{dsVizWizCaptions}, VizWiz-LF~\cite{dsVizWizLF}, What Makes a Visualization Memorable~\cite{dsMemorability} & Image & 512 & 24\,576 & 6 \\
\multirow{2}{*}{User-independent} & \multirow{2}{*}{E2} & Mind2Web~\cite{dsMind2Web}, Persona2Web-objective~\cite{dsPersona2Web}, WebArena~\cite{dsWebArena} & Text & 476 & 30\,464 & 8 \\
 &  & Dont-Click-RUC~\cite{dsRUC}, MUIAnno~\cite{dsMUIAnno} & Image & 319 & 15\,312 & 6 \\
\bottomrule\end{tabular}
\else
\begin{tblr}{width=0.9\textwidth,colspec={Q[l,wd=.14\textwidth] l X[3,l] lrrr},cells={valign=h},colsep=4pt,rowsep=3pt,column{1}={leftsep=0pt},column{Z}={rightsep=0pt},hline{1,Z}={0.08em},hline{2,4}={0.05em}}
Scope & Exp. & Datasets & Modality & $n$ & Calls & Models \\
\SetCell[r=2]{l} User-dependent & \SetCell[r=2]{l} E1 & Ads-Inaccessibility~\cite{dsAds}, AUTALIC~\cite{dsAutalic}, Dark Patterns~\cite{dsDarkPatterns}, EASIER~\cite{dsEasier}, Tabular Accessibility~\cite{dsTabular} & Text & 536 & 34\,304 & 8 \\
 &  & Alttext-ITStrained~\cite{dsAlttext}, ContextRef~\cite{dsContextRef}, CVD Figures~\cite{dsCVD}, Kreiss~\cite{dsKreiss}, SlideAudit~\cite{dsSlideAudit}, VizWiz-Captions~\cite{dsVizWizCaptions}, VizWiz-LF~\cite{dsVizWizLF}, What Makes a Visualization Memorable~\cite{dsMemorability} & Image & 512 & 24\,576 & 6 \\
\SetCell[r=2]{l} User-independent & \SetCell[r=2]{l} E2 & Mind2Web~\cite{dsMind2Web}, Persona2Web-objective~\cite{dsPersona2Web}, WebArena~\cite{dsWebArena} & Text & 476 & 30\,464 & 8 \\
 &  & Dont-Click-RUC~\cite{dsRUC}, MUIAnno~\cite{dsMUIAnno} & Image & 319 & 15\,312 & 6 \\
\end{tblr}
\fi

\end{table*}

\subsection{Metrics}

In order to measure the LLM judgment performance, we compute five metrics:
\begin{enumerate}
    \item \textit{Error rate} (ER) is the percentage of LLM judgments that disagree with reference data.
    \item \textit{False positive rate} (FPR), or false alarm rate, measures the percentage of negative items incorrectly reported as problematic.
    \item \textit{False negative rate} (FNR), or miss rate, measures the percentage of problems that are incorrectly missed.
    \item \emph{Sensitivity} ($d^\prime$) is the ability to discriminate positive from negative cases.
    A more sensitive model can discern more positive cases from negative cases correctly.
    \item \emph{Criterion} ($c$) or \emph{bias} is a model's evidence threshold for a positive judgment~\cite{green1966signal,stanislaw1999calculation}.
    A lower criterion (i.e., requiring weaker evidence) results in more false positives, while a higher criterion results in more false negatives~\cite{green1966signal}.
\end{enumerate}

As our goal is to understand how different prompting techniques \textit{change} model performance, we primarily report the differences ($\Delta$) between these techniques.
In user-dependent tasks (E1), the data available supported computing FPR, FNR, $d^\prime$, and $c$, because the reference data provide positive and negative labels.
In user-independent tasks (E2), due to how datasets are structured, we are only able to identify a correct answer or action, but not positive and negative classes (e.g., we know a correct interface element for an action, but cannot classify it into a positive or a negative class).
Therefore, we can only compare error rates for E2.
We additionally report the percentage of corrected errors and newly introduced errors as descriptive statistics to help explain why error rates change.

\begin{figure*}[ht]
\centering
\iflatexml
\begin{minipage}{600.000pt}\centering\lxAddClass{ltx_flex_cell}\includegraphics[width=600.000pt]{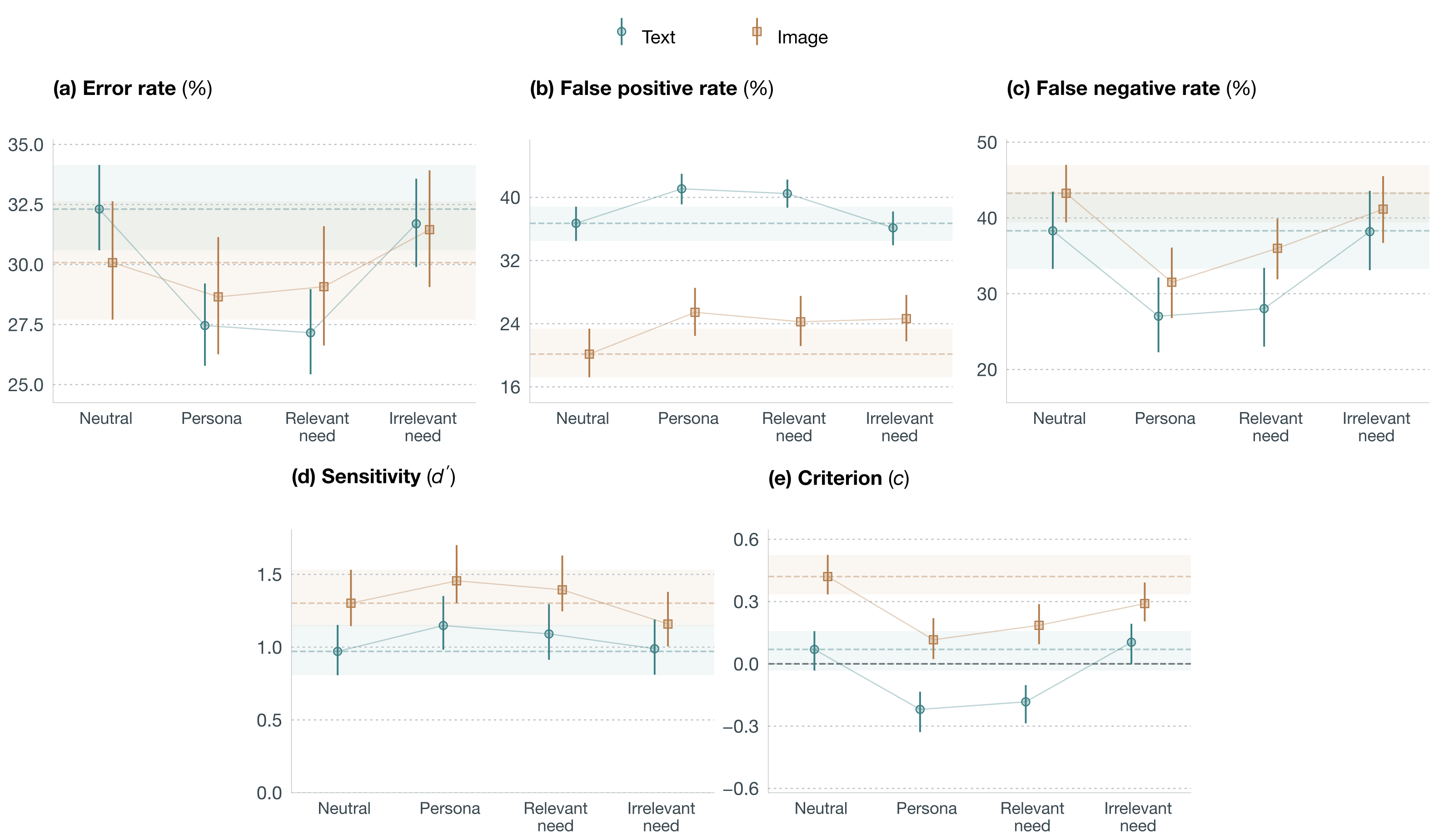}\end{minipage}
\else
\includegraphics[width=0.95\textwidth]{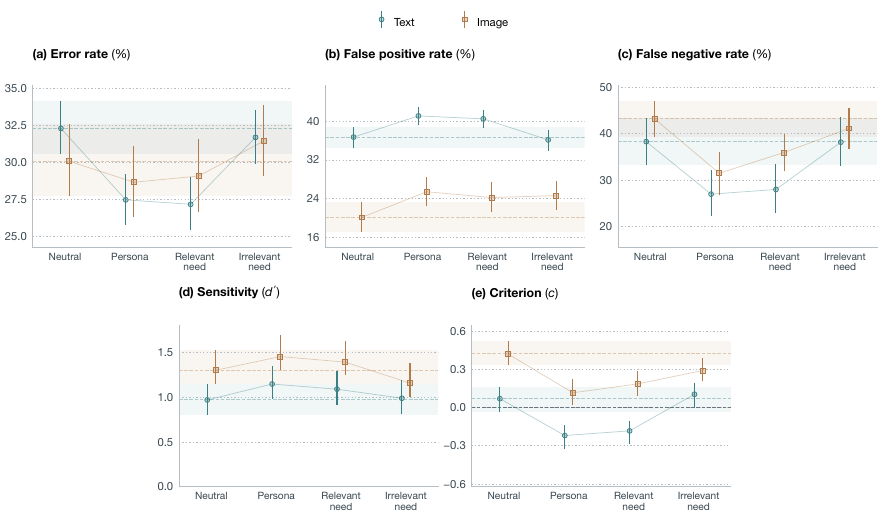}
\fi
\caption{E1. Judgment performance by prompt condition for text and image tasks. Error bars show 95\% confidence intervals. Shading highlights the intervals for neutral prompting. The dashed line in (e) marks a criterion of zero.}
\label{fig:e1-overview}
\Description{Five panels compare error rate, false positive rate, false negative rate, sensitivity, and criterion across neutral, persona, relevant-need, and irrelevant-need prompts. Each panel shows text and image estimates with confidence intervals.}
\end{figure*}

\subsection{E1: \texorpdfstring{\protect\revdel{User-dependent}\protect\revadd{User-Dependent}}{User-Dependent} Tasks}\label{exp:1}

Figure~\ref{fig:e1-overview} shows the measured differences between the prompt conditions on user-dependent tasks.
We first describe the results between the neutral,  persona, and relevant need conditions, then report comparison with irrelevant need.
The detailed data tables are available in Appendix~\ref{app:rq1-details}.

\subsubsection{Error Rate, False Positive Rate, False Negative Rate}
We found that both persona prompting and describing a relevant need reduced error relative to neutral prompting:
error rate reduces from 31\% to 28\% with persona ($p<0.001$) and relevant needs ($p<0.001$).
However, \revdel{but }there was not a significant difference between the two methods ($p=0.78$).

How were the error rates reduced?
Across models and modalities, we observe the same pattern: both persona and need-based prompting increased false positive rates (by 15--19\%) while decreasing false negative rates (by 20--28\%).
Persona prompting also produced a small increase in sensitivity ($\Delta d^{\prime}=0.163$, $p=0.043$), about 0.16 SD of additional separation between problematic and acceptable items.
The sensitivity change with a relevant need was smaller and not significant ($\Delta d^{\prime}=0.103$, $p=0.13$).
Criterion was significantly lower for both persona prompting ($\Delta c=-0.30$) and relevant need ($\Delta c=-0.24$, both $p<0.001$), indicating a greater tendency to flag issues.
Both methods therefore identified more errors correctly at the cost of more false positives, with a small improvement in sensitivity also detectable for persona prompting.

\begin{figure}[htbp]
\centering
\iflatexml
\begin{minipage}{300.821pt}\centering\lxAddClass{ltx_flex_cell}\includegraphics[width=300.821pt]{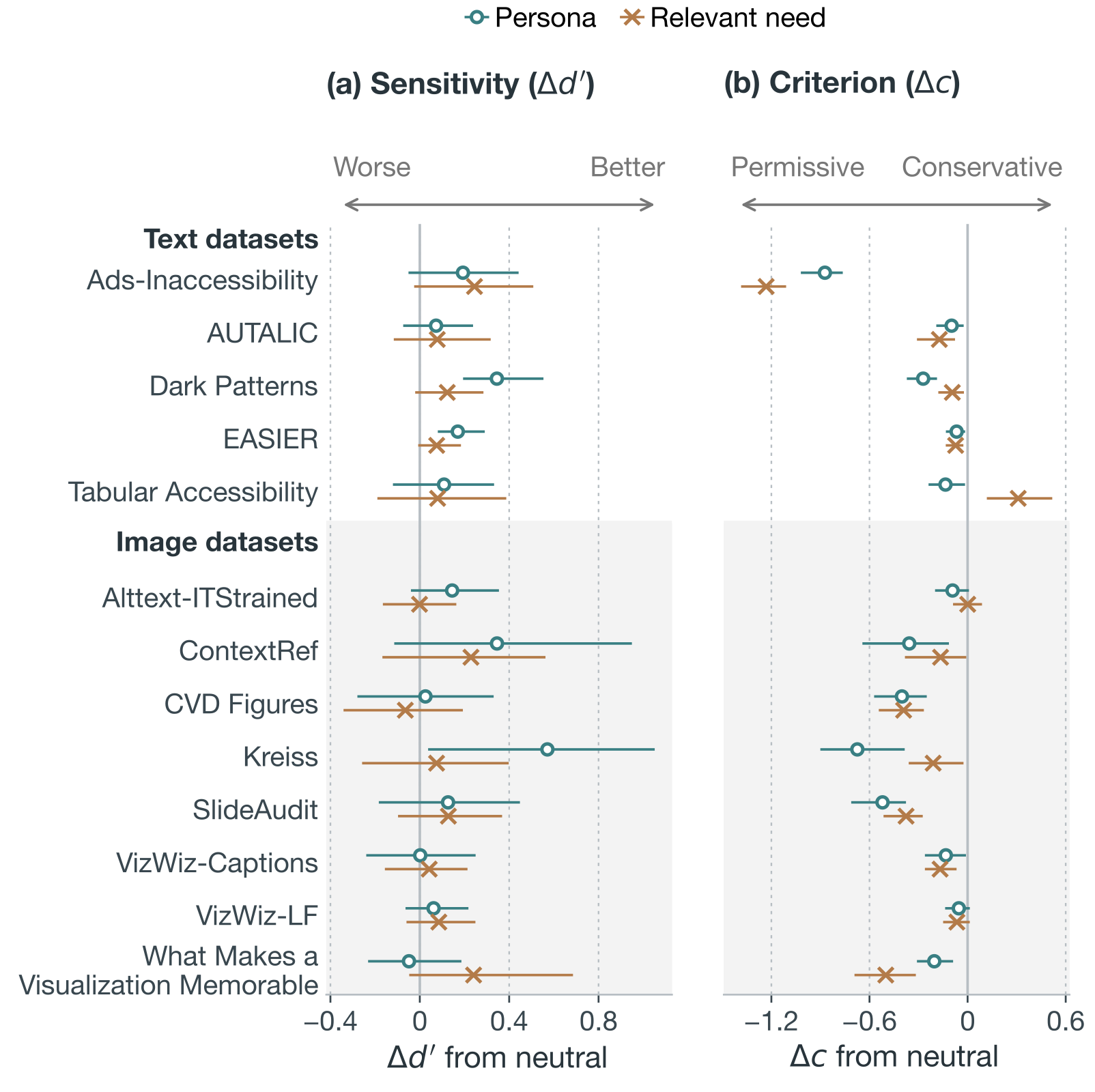}\end{minipage}
\else
\includegraphics[width=\columnwidth]{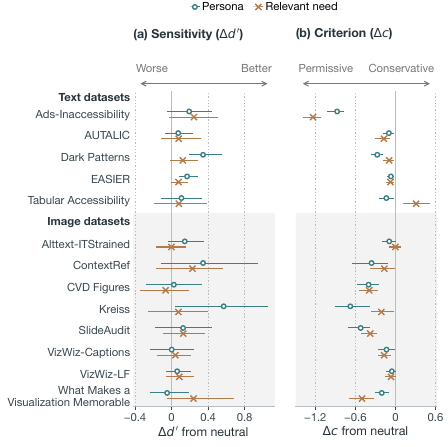}
\fi
\caption{E1. Changes in sensitivity and decision criterion relative to neutral prompting, averaged across models and prompt phrasings. Higher sensitivity indicates better discrimination between positive and negative cases. A lower criterion indicates that less evidence is required to flag a problem. Error bars indicate 95\% confidence intervals.}
\Description{Two dot-and-whisker panels compare persona and relevant-need prompting with neutral across thirteen datasets. The left panel shows changes in sensitivity, and the right shows changes in criterion. Text and image datasets are labeled separately.}
\label{fig:judgment-dataset-effects}
\end{figure}

\subsubsection{Sensitivity and Criterion}\label{sec:e1-sdt}

In sensitivity, the improvement from neutral to persona is statistically significant in text tasks ($\Delta d^{\prime}=0.178$, $p=0.007$),
but not image tasks ($\Delta d^{\prime}=0.154$, $p=0.36$) despite similar estimated gains.
This means the models achieved better discerning power in the text tasks evaluated.
In addition, neither modality showed a significant sensitivity difference between persona prompting and need-based prompting.

The absolute criterion values showed different starting thresholds: the neutral criterion did not significantly differ from zero in text tasks ($c=0.070$, $p=0.22$), but was significantly positive in image tasks ($c=0.420$, $p<0.001$, tends \textit{not} to flag problems).
In image tasks, persona prompting moved a conservative neutral criterion closer to zero ($\Delta c=-0.304$, $p<0.001$).
In text tasks, the neutral criterion was already close to zero, and persona prompting shifted it below zero ($\Delta c=-0.289$, $p<0.001$), toward flagging problems.
Relevant needs showed the same directional pattern: criterion decreased in image tasks ($\Delta c=-0.235$, $p<0.001$) and in text tasks ($\Delta c=-0.252$, $p<0.001$).

Figure~\ref{fig:judgment-dataset-effects} shows the changes in sensitivity and criterion relative to neutral for each dataset.
\revadd{When the 13 datasets are combined, persona prompting compared with neutral prompting lowered the criterion ($\Delta c=-0.29$, $p=0.002$) and the miss rate ($-10.7$ percentage points, $p=0.002$) on average, but the size of both changes differed widely between datasets ($I^2=0.95$ and $0.94$). The small sensitivity gain ($\Delta d^{\prime}=0.13$, $p=0.002$) differed little between datasets ($I^2=0.27$). The error-rate reduction differed between datasets and was not significant ($-2.6$ percentage points, $p=0.063$, $I^2=0.91$). We provide the pooled effects for all E1 contrasts in Table~S2 of the supplementary material.}\revnote{Meta-review (1), R1: E1 effects pooled across datasets, with heterogeneity.}

\begin{table}[ht]
  \centering
  \small
\setstretch{1}
\caption{E2. Comparing prompt framing and need relevance on user-independent tasks.}\label{tab:e2}\label{tab:experiments-matched-e3}
\small\setlength{\tabcolsep}{4pt}\renewcommand{\arraystretch}{1.2}
\experimenttable{\begin{tabular}{@{}lrrrr!{\hspace{0.25em}}r@{}}\toprule
Contrast & New errors & Corrected & $\Delta$ER & \% & $p$ \\\midrule
\multicolumn{6}{@{}l}{\textit{Framing}} \\
\hspace{1.2em}Need -- Neutral & \(2.22\%\) & \(2.55\%\) & \(-0.33\) & \(-0.4\) & \(0.56\) \\
\midrule
\hspace{1.2em}Persona -- Neutral & \(2.28\%\) & \(2.35\%\) & \(-0.07\) & \(-0.1\) & \(0.73\) \\
\midrule
\hspace{1.2em}Need -- Persona & \(2.17\%\) & \(2.42\%\) & \(-0.25\) & \(-0.3\) & \(0.56\) \\
\midrule
\multicolumn{6}{@{}l}{\textit{Need relevance}} \\
\hspace{1.2em}Need -- Irrelevant & \(1.98\%\) & \(2.99\%\) & \cellcolor{significantgreen}\(-1.00\) & \cellcolor{significantgreen}\(-1.4\) & \cellcolor{significantgreen}\(<.001\) \\
\midrule
\hspace{1.2em}Irrelevant -- Neutral & \(3.02\%\) & \(2.34\%\) & \cellcolor{significantgreen}\(0.68\) & \cellcolor{significantgreen}\(+0.9\) & \cellcolor{significantgreen}\(0.005\) \\
\bottomrule\end{tabular}}
\iflatexml
\setlength{\experimentnoteswidth}{\linewidth}
\else
\ifdim\wd\experimentbox>\textwidth\resizebox{\textwidth}{!}{\usebox{\experimentbox}}\else\usebox{\experimentbox}\fi
\setlength{\experimentnoteswidth}{\wd\experimentbox}
\ifdim\experimentnoteswidth>\textwidth\setlength{\experimentnoteswidth}{\textwidth}\fi
\fi
\par\smallskip\noindent\begin{minipage}{\experimentnoteswidth}
\footnotesize\raggedright
\setlength{\leftmargini}{1em}
\begin{itemize}
\item \% denotes relative changes.
\item Green background marks differences with adjusted $p<0.05$.
\item \revadd{We provide 95\% confidence intervals for these contrasts in Table~S1 of the supplementary material.}\revtag{R2}
\end{itemize}
\end{minipage}
\end{table}

\subsubsection{Relevant and \texorpdfstring{\protect\revdel{irrelevant needs}\protect\revadd{Irrelevant Needs}}{Irrelevant Needs}}
We additionally tested the effect of using an irrelevant need and found the difference in error rate compared to neutral prompting to be not significant ($p=0.24$).
In image tasks, both relevant and irrelevant needs significantly increased FPR relative to neutral, by 20.3\% and 22.3\%, respectively (both $p<0.001$), with no significant difference between the two ($p=0.94$).
In text tasks, relevant needs increased FPR by 10.3\% ($p=0.021$), while \revdel{change in}\revadd{the change with} irrelevant needs was not significant ($p=0.92$).
FPR was also significantly higher with relevant than irrelevant needs in text tasks ($\Delta\mathrm{FPR}=+4.34$ percentage points, $p<0.001$).
The benefit of relevant needs is in detecting more reference problems.
Across modalities, a relevant need reduces FNR by around 20\% relative to neutral ($p<0.001$), while the reduction with an irrelevant need is not significant ($p=0.24$).

\revdel{Persona prompting and relevant needs reduced overall error in the combined results by detecting more problems, at the cost of more false positives.
Both lowered the reporting threshold: models are more likely to flag a problem than neutral prompting.
Persona prompting also showed a modest sensitivity gain, but there was not a clear advantage over relevant needs.
In addition, including irrelevant needs did not significantly reduce overall error but increased false positives in image tasks.}\revnote{R1 (minor): Summary removed because the guidelines that follow restate it.}

\subsection{E2: User-Independent Tasks}\label{exp:2}

Table~\ref{tab:e2} shows the differences between prompt conditions on user-independent tasks.
We found no significant reduction in error from either persona prompting ($p=0.73$) or describing a relevant need ($p=0.56$), compared with neutral prompting.
The difference between relevant need and persona prompting is also small and not significant ($p=0.56$).
However, including an irrelevant need increased error by 0.9\% ($p=0.005$).

Despite the small changes in error rate, the models still behaved differently under different prompting conditions.
All prompting conditions introduced 2--3\% new errors, while also correcting 2--3\% errors compared to neutral prompting.

\subsection{Guidelines from RQ1}
\label{sec:guidelines-rq1}

We answer RQ1 with three persona use guidelines derived from the experiment results.

\paragraph{G1: Use \texorpdfstring{\protect\revdel{persona}\protect\revadd{personas}}{personas} or relevant needs to support problem detection on user-dependent tasks.}
In E1, both prompting methods reduced error by approximately 2.6--2.7 percentage points by detecting more problems correctly, although they also produced more false positives.
Persona prompting showed a modest sensitivity gain in text tasks, indicating better separation of problematic and acceptable items.
\revdel{However, neither the text nor image comparison established an advantage of persona prompting over need-based prompting.}
\revadd{However, persona prompting was not significantly better than need-based prompting on either text or image tasks.}\revnote{R2 (point 4): wording.}
For tasks with user-independent answers (E2), neither method significantly improved accuracy over neutral prompting.
\revadd{Across datasets, both prompts reduced misses on average, but the size of the reduction varied widely between datasets. We report this variation in Section~\ref{sec:e1-sdt} and Table~S2 of the supplementary material.}\revnote{R1: scopes G1 to what holds across datasets.}

\paragraph{G2: Expect more false positives when using persona or need-based prompting.}
E1 supports using either framing to catch more reference problems in the tested sample.
However, the same prompts raise more false positives.
\revdel{A screening application would need to account for those additional flags, and these prediction experiments do not establish that the resulting review workload is worthwhile.}\revnote{R1 (minor): sentence removed because Table~1 and the Discussion already make this point.}

\paragraph{G3: Avoid prompting with irrelevant needs.}
In E1, an irrelevant need increased FPR on image tasks relative to neutral prompting without significantly reducing FNR in either modality.
In E2, an irrelevant need increased error by 0.68 percentage points relative to neutral prompting.
\revadd{Across datasets, relevant needs had fewer misses and higher sensitivity than irrelevant needs on average. The increase in error from irrelevant needs relative to neutral prompting varied between datasets. We report this variation in Table~S2 of the supplementary material.}\revnote{R1: scopes G3 to what holds across datasets.}
E1 and E2 demonstrate that it is important to make sure the persona or need-based prompts are tailored to the specific task and to avoid reusing the same prompt containing unrelated needs on different tasks.


\section{RQ2: Prediction from a User's Rating History}
\label{rq2}

\textit{How should a user's rating history be used for personalized prediction?}

\subsection{Procedure}
Our examination is motivated by methods proposed in prior work that statistically learn from a person's history~\cite{koren2009matrix}, use or select data from a person's history for prompting~\cite{hwang2023opinions,salemi2024lamp}, and interpret a person's history to support predictions~\cite{joshi2025rationalization}.
In our first experiment, E3, we aim to examine the effect of history length and different methods of learning from personal history data.
In our second experiment, E4, we additionally examine whether using an LLM to interpret a person's history is helpful.

\begin{table*}[h]
  \centering
  \small
\caption{Datasets used for RQ2 experiments.}\label{tab:datasets-rq2}
\small\setlength{\tabcolsep}{4pt}\renewcommand{\arraystretch}{1.2}
\iflatexml
\begin{tabular}{lp{.42\textwidth}lrrrr}\toprule
Exp. & Datasets & Modality & Items & People & {Calls} & Models \\
\midrule
\multirow{2}{*}{E3} & Caption-Occlusion~\cite{dsCaption}, DHH Word Complexity~\cite{dsDHH}, POPQUORN Offensiveness and POPQUORN Politeness~\cite{dsPOPQUORN} & Text & 619 & 200 & 75,596 & 8 \\
 & Aesthetics~\cite{dsAesthetics}, CVD Figures~\cite{dsCVD}, Homepage~\cite{dsHomepage}, Kreiss~\cite{dsKreiss} & Image & 569 & 200 & 49,196 & 6 \\
\multirow{2}{*}{E4} & Caption-Occlusion~\cite{dsCaption}, DHH Word Complexity~\cite{dsDHH} & Text & 101 & 30 & 6,384 & 8 \\
 & Aesthetics~\cite{dsAesthetics}, CVD Figures~\cite{dsCVD}, Homepage~\cite{dsHomepage}, Kreiss~\cite{dsKreiss} & Image & 588 & 210 & 33,048 & 6 \\
\bottomrule\end{tabular}
\else
\begin{tblr}{width=0.8\textwidth,colspec={l X[3,l] lrr Q[r] r},cells={valign=h},colsep=4pt,rowsep=3pt,column{1}={leftsep=0pt},column{Z}={rightsep=0pt},hline{1,Z}={0.08em},hline{2,4}={0.05em}}
Exp. & Datasets & Modality & Items & People & {Calls} & Models \\
\SetCell[r=2]{l} E3 & Caption-Occlusion~\cite{dsCaption}, DHH Word Complexity~\cite{dsDHH}, POPQUORN Offensiveness and POPQUORN Politeness~\cite{dsPOPQUORN} & Text & 619 & 200 & 75,596 & 8 \\
 & Aesthetics~\cite{dsAesthetics}, CVD Figures~\cite{dsCVD}, Homepage~\cite{dsHomepage}, Kreiss~\cite{dsKreiss} & Image & 569 & 200 & 49,196 & 6 \\
\SetCell[r=2]{l} E4 & Caption-Occlusion~\cite{dsCaption}, DHH Word Complexity~\cite{dsDHH} & Text & 101 & 30 & 6,384 & 8 \\
 & Aesthetics~\cite{dsAesthetics}, CVD Figures~\cite{dsCVD}, Homepage~\cite{dsHomepage}, Kreiss~\cite{dsKreiss} & Image & 588 & 210 & 33,048 & 6 \\
\end{tblr}
\fi

\end{table*}

\subsubsection{E3 Procedure}
E3 compares personalization techniques (\textit{population} and \textit{personal history} corrections) and history lengths (0, 1, 5, 12).
We compare their effects on prediction accuracy.
In all techniques, for each item, we ask the model to directly provide an estimated rating for a given task, which we call the \textit{neutral} condition.
We evaluate two types of population correction methods: \textit{Full population} correction uses all available ratings from other people for all tasks other than the one under test.
\textit{25-rating} correction uses 25 ratings from other people randomly sampled from the full population, excluding the current item, averaged over 200 repetitions.

In personal history correction, 
\textit{few-shot} history prompting additionally includes the person's previous paired <item, rating> records in the prompt.
The \textit{calibrated} history method builds on the full population correction to adjust with personalization.
In it, we adapt regularized bias models for rating prediction~\cite{koren2009matrix} and use a population offset plus a person-specific correction with a bias term.
The detailed calibration method is explained in Appendix~\ref{app:rating-calibration}.

\revadd{To test whether the LLM adds information beyond the human ratings, we compare with two \textit{non-LLM baselines} that use the same ratings without an LLM, one for each history method: a \textit{non-LLM calibrated} baseline for calibrated history and a \textit{non-LLM similarity-weighted} baseline for few-shot prompting.
In both, we first predict how people in general rate an item with a regression fitted to other people's ratings, using an embedding of the item's text or image.
In the non-LLM calibrated baseline, we then add the same personal correction as calibrated history, with the regression prediction in place of the LLM prediction.
In the non-LLM similarity-weighted baseline, we instead weight each history item in this correction by its similarity to the target item, because in few-shot prompting the LLM can also give more weight to similar history items.
We describe the embedding models, the regression fitting, and the similarity weighting in Appendix~\ref{app:baselines}.}\revnote{R3: non-LLM predictors using the same human data.}

\subsubsection{E4 Procedure}
E4 uses five personal history items as a baseline for analyzing whether including LLM-generated rationales of a person's rating history helps with prediction.
We use the best evaluated method proposed in prior work~\cite{joshi2025rationalization} (PB\&J guided by the primal world beliefs theory) to generate rationales for history items.


\subsubsection{Data Scope}
In both experiments, we require there be multiple ratings ($\geq 12$) linked to each participant.
Only eight datasets met this requirement, including four text-based datasets and four image-based datasets.
Table~\ref{tab:datasets-rq2} maps the datasets to the experiments and shows the number of target items and prediction calls used, separated by modality.
Same as in RQ1, text tasks use eight models and image tasks use six.
We used two prompt phrasings for each condition.

E3 includes 200 people in both text and image tasks. 
nMAE includes all 200 people per modality, while PRE includes the 174 text and 177 image participants with at least one unequal target pair. 
Comparisons are paired on observations available for both methods.
E4 includes 30 and 210 people in text and image tasks, respectively.

\subsection{Metrics}
In RQ2, we report \textit{normalized mean absolute error} (nMAE) and pairwise ranking error. nMAE divides each absolute prediction error by the dataset's rating-scale range for normalization.
It then computes averages within person and across people. 
For example, on the nMAE scale, a change of 0.10 is a 10-point change on a 0--100 rating scale.
It measures how close the numerical prediction values are to the human ratings.

We also evaluate whether a technique's ratings matched the ordering of a person's ratings.
To do so we measure pairwise ranking accuracy (PRA), adapting Beutel et al.'s pairwise comparison~\cite{beutel2019pairwise} to individual ratings.
It is the percentage of item pairs for which the model correctly predicts which item the person rates higher.

We exclude pairs with equal human ratings, assign predicted ties 0.5 error (equivalent to random tie-breaking in expectation), and average accuracy across people.
For consistency of direction, we report \textit{pairwise ranking error} (PRE), defined as $100\%-\mathrm{PRA}$, so lower values indicate better predictions for both metrics.


\subsection{E3: Using Rating History for Prediction}\label{exp:3}

\begin{figure*}[ht]
\centering
\iflatexml
\begin{minipage}{600.000pt}\centering\lxAddClass{ltx_flex_cell}\includegraphics[width=600.000pt]{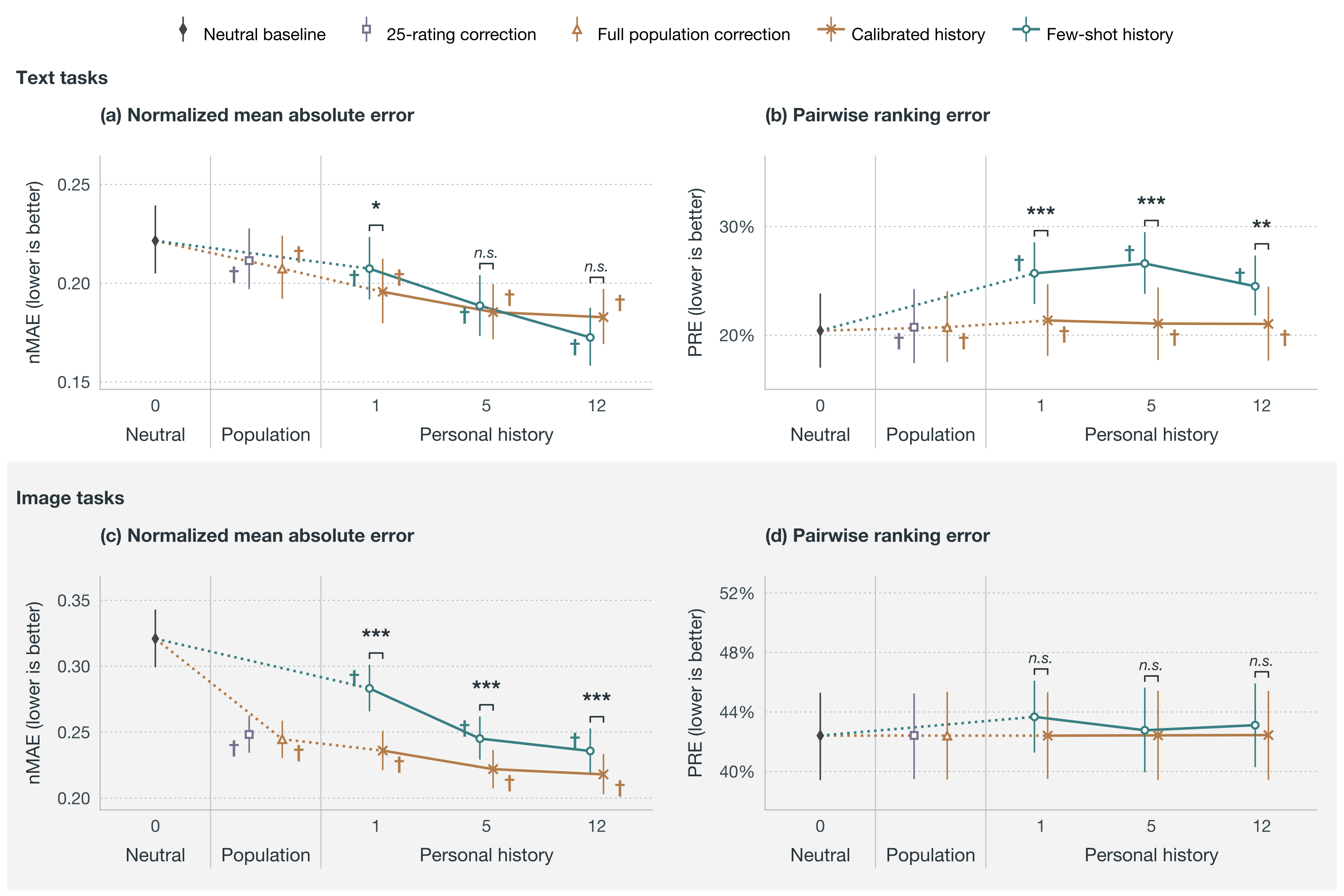}\end{minipage}
\else
\includegraphics[width=0.95\textwidth]{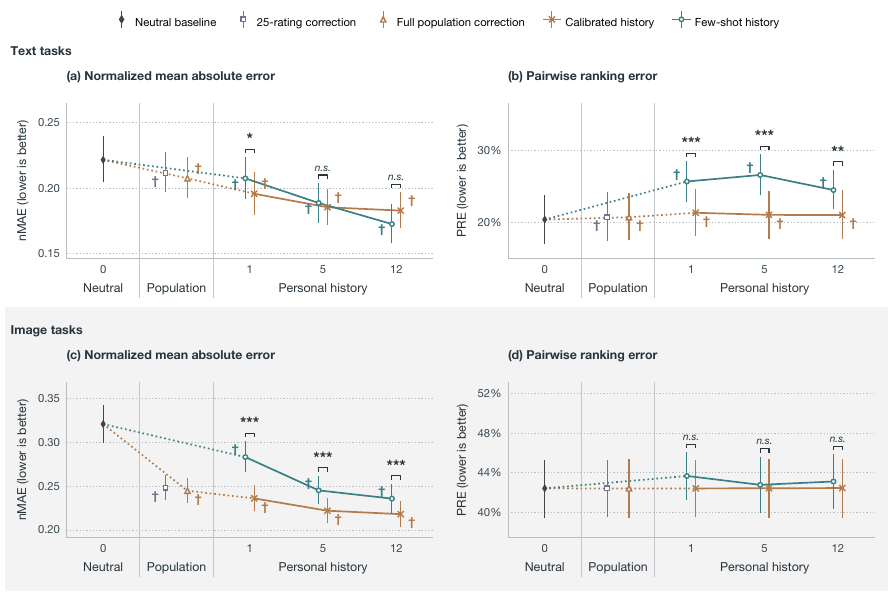}
\fi
\caption{E3. Rating and ranking errors for text tasks (top) and image tasks (bottom), with 95\% confidence intervals.
    Both \revdel{personal-history}\revadd{personal history} methods share the neutral baseline (0).
As calibrated history builds on population correction, we plot population correction methods to its left.
\texttt{\dag} marks significant difference from neutral $(p<0.05)$. * = $p<0.05$; ** = $p<0.01$; *** = $p<0.001$; $n.s.$ = $p\geq0.05$.}
\Description{Four panels show normalized mean absolute error on the left and pairwise ranking error on the right. Text tasks occupy the top row, and image tasks occupy the shaded bottom row. Population and personal history corrections lower rating error. On text tasks, calibrated and few-shot history increase ranking error, and on image tasks, ranking error remains near neutral.}
\label{fig:history-length-combined}
\label{fig:history-length-text}
\label{fig:history-length-image}
\end{figure*}

Figure~\ref{fig:history-length-combined} shows comparisons between neutral, population correction, and personal history correction techniques.
The detailed data tables are available in Appendix~\ref{app:e3-details}.

\subsubsection{Population Correction}

Over a neutral prompt, without using the target person's history, full population correction reduces nMAE by 6.4\% on text tasks and by 23.7\% on image tasks (both $p<0.001$).
25-rating correction reduces nMAE by 4.5\% on text tasks ($p=0.016$) and by 22.6\% on image tasks ($p<0.001$).
Both population corrections slightly increase PRE on text tasks ($+0.32$ percentage \revdel{points;}\revadd{points,} $p<0.001$ and $p=0.001$), with no significant change on image tasks (both $p=1.0$).

\subsubsection{Text Tasks}

Relative to neutral, personal calibration reduced nMAE by 11.7--17.5\% and few-shot prompting by 6.4--22.1\% across history lengths of 1, 5, and 12 (all $p\leq0.023$).
Relative to full population correction, personal calibration reduced nMAE with 5 and 12 history items by 10.8\% and 12.1\%, respectively (both $p<0.001$), while few-shot prompting reduced nMAE at these lengths by 9.0\% and 16.8\%, respectively ($p=0.012$ and $p<0.001$).
Few-shot prompting had 6.1\% higher nMAE than personal calibration with one history rating \revdel{($p=0.014$);}\revadd{($p=0.014$), and} the differences at 5 and 12 ratings were not significant ($p=0.50$ and $p=0.15$).
Neither technique reduced pairwise ranking error relative to full population correction.
Relative to neutral, calibrated history increased PRE by 0.5--0.9 percentage points (all $p\leq0.001$), and few-shot prompting increased PRE by 4.1--6.2 percentage points (all $p\leq0.003$).

\subsubsection{Image Tasks}

Relative to neutral, personal calibration reduced nMAE by 26.5--32.1\% and few-shot prompting by 11.7--26.5\% across history lengths of 1, 5, and 12 (all $p<0.001$).
Personal calibration with 5 and 12 history items reduced nMAE by 9.3\% and 10.9\% relative to full population correction (both $p<0.001$), while few-shot prompting showed no significant reduction at either length.
Few-shot prompting had 20.0\%, 10.5\%, and 8.1\% higher nMAE than calibrated history at lengths of 1, 5, and 12, respectively (all $p<0.001$).
Neither technique significantly changed pairwise ranking error relative to neutral or full population correction at any history length.

\begin{figure}[htbp]
\centering
\iflatexml
\begin{minipage}{300.821pt}\centering\lxAddClass{ltx_flex_cell}\includegraphics[width=300.821pt]{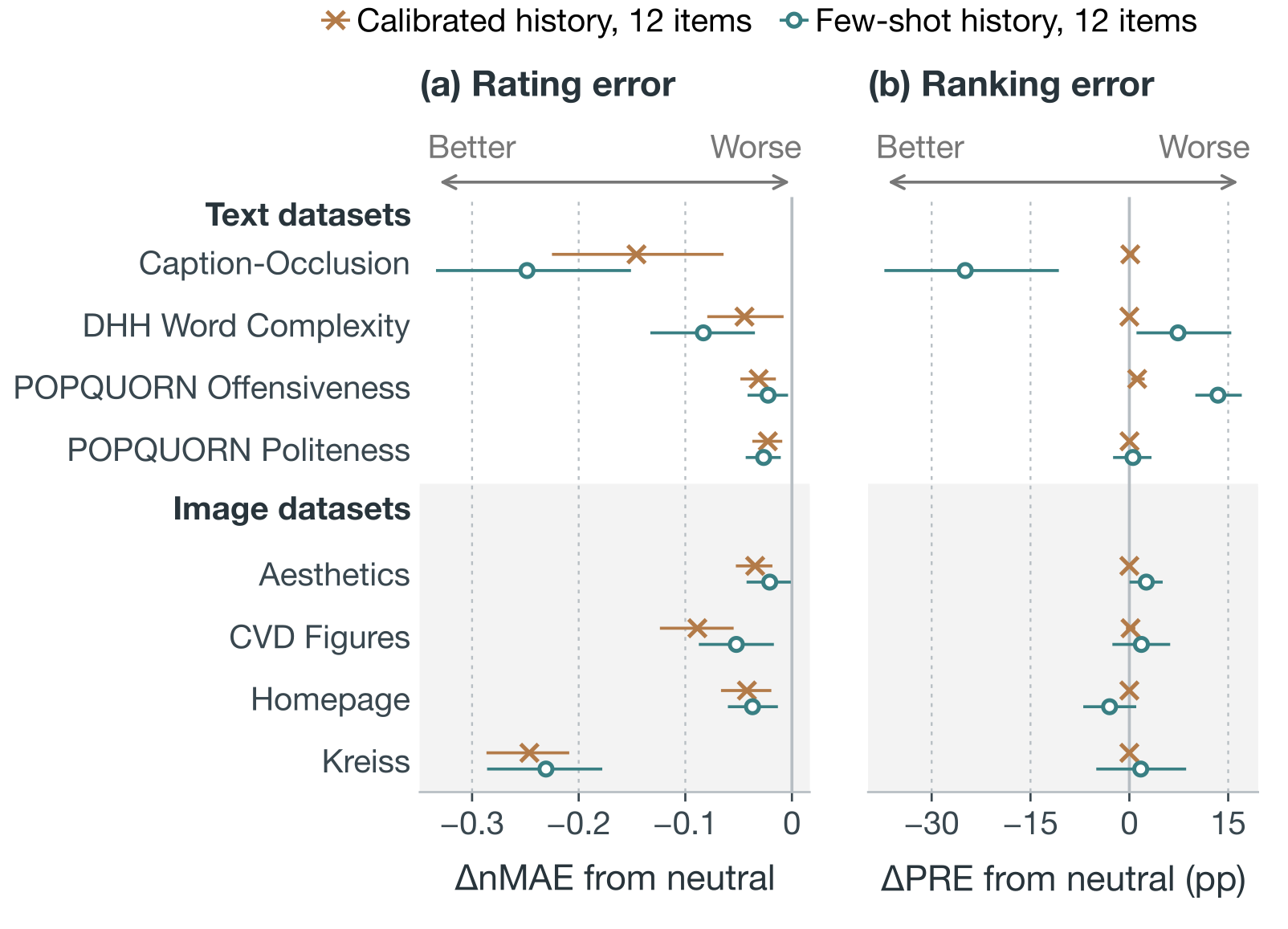}\end{minipage}
\else
\includegraphics[width=\columnwidth]{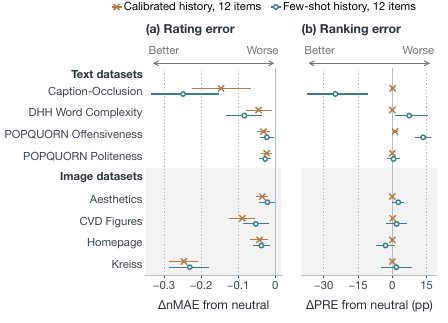}
\fi
\caption{E3. Changes in rating and ranking errors relative to neutral prompting. Both methods use 12 past ratings per person. Negative values indicate lower error. Error bars indicate 95\% confidence intervals.}
\Description{Two dot-and-whisker panels compare calibrated and few-shot history with neutral on eight dataset--rating-task combinations, reporting changes in normalized mean absolute error and pairwise ranking error. Text and image tasks are labeled separately.}
\label{fig:history-dataset-effects}
\end{figure}

\begin{table}[ht]
\centering\small\setstretch{1}
\caption{E4. Comparing the normalized mean absolute error (nMAE) and pairwise ranking error (PRE) between using LLM-generated rationales and 5-shot history.}\label{tab:pbj}
\setlength{\tabcolsep}{4pt}\renewcommand{\arraystretch}{1.2}
\experimenttable{\iflatexml
\begin{tabular}{@{}lrrrrrr@{}}
\else
\begin{tabular}{@{}lrrrrrrrr@{}}
\fi\toprule
& \multicolumn{3}{c}{nMAE $\downarrow$} & \multicolumn{3}{c}{PRE (\%) $\downarrow$} \\
\cmidrule(lr){2-4}\cmidrule(l){5-7}
Modality & Rationale & 5-shot & $p$ & Rationale & 5-shot & 
$p$ \\\midrule
Text & \(0.167\) & \(0.156\) & \(0.31\) & \(29.9\) & \(28.0\) & \(0.44\) \\
\midrule
Image & \(0.234\) & \(0.232\) & \(0.71\) & \(50.5\) & \(50.2\) & \(0.75\) \\
\bottomrule\end{tabular}}
\iflatexml
\setlength{\experimentnoteswidth}{\linewidth}
\else
\ifdim\wd\experimentbox>\textwidth\resizebox{\textwidth}{!}{\usebox{\experimentbox}}\else\usebox{\experimentbox}\fi
\setlength{\experimentnoteswidth}{\wd\experimentbox}
\ifdim\experimentnoteswidth>\textwidth\setlength{\experimentnoteswidth}{\textwidth}\fi
\fi
\end{table}

Figure~\ref{fig:history-dataset-effects} shows the dataset-level changes relative to neutral for 12-item histories.
Across datasets, both methods decreased mean absolute error, but few-shot history had highly variable ranking errors compared to numerical calibration.
\revadd{Across the eight dataset--rating tasks, the improvement of calibrated history over population correction was consistent ($-0.024$ nMAE at 12 items, $p<0.001$, $I^2=0$), while improvements over neutral prompting varied widely between datasets ($I^2=0.88$--$0.97$).}\revnote{Meta-review (1), R1: E3 effects pooled across datasets, with heterogeneity.}

\begin{revblock}
\subsubsection{Comparison with Non-LLM Baselines}\label{sec:e3-baselines}
On text tasks, calibrated history had lower rating error than the non-LLM calibrated baseline at every history length (all $p<0.05$), and few-shot prompting had lower rating error than the non-LLM similarity-weighted baseline at 12 items ($p=0.003$) but not at 1 or 5 items.
On image tasks, calibrated history and the non-LLM calibrated baseline did not differ significantly ($p\geq0.36$), and few-shot prompting had higher rating error than the non-LLM similarity-weighted baseline at all history lengths (all $p\leq0.001$).
Full results are available in Appendix~\ref{app:baselines}.\revnote{R3: does the LLM add information beyond human data? Yes on text, not on image.}
\end{revblock}

\revdel{Both population corrections reduced absolute error, with smaller reductions on text tasks than on image tasks; they slightly increased ranking error on text tasks and did not change it on image tasks.
Personal history offered additional rating-error reductions through calibration in both modalities and through 5- and 12-shot prompting on text tasks.
Neither technique improved pairwise ranking over neutral prompting. On text tasks, both increased ranking error, with larger increases from few-shot prompting.}\revnote{R1 (minor): Summary removed because the guidelines that follow restate it.}

\subsection{E4: Selecting and Interpreting Rating History}\label{exp:4}

Does explaining a person's past ratings help predict their ratings of new items?
In line with our findings from E3, we choose to use a history length of 5 for this experiment.
We adapted PB\&J's primal world beliefs scaffold to generate potential explanations for each of the 5 history ratings~\cite{joshi2025rationalization}. Each model generated rationales for the history ratings based on the scaffold.
We compared few-shot history with and without the explanations in this experiment.

We included 240 people from the datasets in this experiment covering 689 unique items.
Each model predicted ratings for four items per person, utilizing 5 history items each time, with two prompt phrasings for each condition.
Across all models and items, the average length of a single rationale is 190.1 ($SD=59.4$) characters, or 27.8 ($SD=9.0$) words.

Table~\ref{tab:pbj} compares whether history rationales improve predictions over the same five selected records.
There was no detectable difference between the techniques in either modality.
The relative changes between the absolute errors and the pairwise rankings are also very minor.
Although history items likely carry latent personal preference information, reasoning with an LLM does not seem to extract additional knowledge about the person than simply presenting the history data directly.

\subsection{Guidelines from RQ2}
\label{sec:guidelines-rq2}

We answer RQ2 with four persona use guidelines derived from the experiment results.

\paragraph{G4: Use past ratings to correct predicted rating levels.}
As we have shown in E3, population correction alone reduces rating error before any personal history is used, and personal history correction can offer additional benefits.
For personal correction, in general, we found statistical calibration improves prediction accuracy across models and modalities over neutral with only small variations in pairwise ranking accuracy.
For image tasks, calibration has \revadd{a }clear advantage over few-shot history.
For text tasks, 12-shot prompting had lower estimated error than calibration, but the difference was not significant ($p=0.15$).

\paragraph{G5: Consider prompting with past item--rating examples when predicting ratings for text tasks.}

In E3, few-shot prompting with 5 and 12 history items reduced absolute rating error relative to neutral and full population correction on text tasks.
However, few-shot history increased pairwise ranking error at all three history lengths, and did not significantly reduce absolute error relative to calibration.
Therefore, whether the limited benefit is worth the additional cost (including more tokens spent) should be considered.

\paragraph{G6: Do not assume personal history improves prediction of a person's ranking preferences.}
In E3 and E4, none of the techniques we tested showed improvements in pairwise item ranking over neutral \revdel{prompting; in}\revadd{prompting. In} E3, this comparison assigns predicted ties 0.5 error.
As far as we can tell from the evidence, it is possible to reduce average error in rating prediction, but not the error in predicting which item a person will rank higher.

\paragraph{G7: Avoid inferring rationales of history ratings using LLMs to predict new items.}
E4 shows no significant improvement from generating and including rationales in rating and ranking error, relative to five-shot history, in both modalities.
Considering the potential negative impact of ungrounded \revdel{rationale}\revadd{rationales} and introduction of model biases, we recommend against generating and using rationales to predict a person's future ratings.



\section{RQ3: Population Distributions and Group Differences}
\label{rq3}

\textit{How should LLMs be used to estimate the distribution of opinions?}

\begin{table*}[h]
  \centering
  \small
\caption{Datasets used for RQ3 experiments.}\label{tab:datasets-rq3}
\small\setlength{\tabcolsep}{4pt}\renewcommand{\arraystretch}{1.2}
\iflatexml
\begin{tabular}{llp{.42\textwidth}lrrr}\toprule
Exp. & Comparison & Datasets & Modality & Items & Calls & Models \\
\midrule
\multirow{2}{*}{E5} & \multirow{2}{*}{Forecast methods} & Caption-Occlusion~\cite{dsCaption}, Centering~\cite{dsCentering}, HEUCI~\cite{dsHEUCI} & Text & 60 & 7,008 & 8 \\
 & & Aesthetics~\cite{dsAesthetics}, ContextRef~\cite{dsContextRef}, Homepage~\cite{dsHomepage}, Kreiss~\cite{dsKreiss} & Image & 426 & 50,004 & 6 \\
\multirow{4}{*}{E6} & \multirow{2}{*}{Population ratings} & AUTALIC~\cite{dsAutalic}, Caption-Occlusion~\cite{dsCaption}, Centering~\cite{dsCentering}, DHH Word Complexity~\cite{dsDHH}, HEUCI~\cite{dsHEUCI} & Text & 221 & 3,192 & 8 \\
 & & Aesthetics~\cite{dsAesthetics}, CanGPTs-Evaluate~\cite{dsCanGPTs}, CVD Figures~\cite{dsCVD}, Homepage~\cite{dsHomepage}, Kreiss~\cite{dsKreiss} & Image & 338 & 4,506 & 6 \\
 & \multirow{2}{*}{Group ratings} & Caption-Occlusion~\cite{dsCaption}, Centering~\cite{dsCentering} & Text & 156 & 13,616 & 8 \\
 & & Aesthetics~\cite{dsAesthetics}, Kreiss~\cite{dsKreiss} & Image & 182 & 12,018 & 6 \\
\bottomrule\end{tabular}
\else
\begin{tblr}{width=0.9\textwidth,colspec={l Q[l,wd=.16\textwidth] X[3,l] lrrr},cells={valign=h},colsep=4pt,rowsep=3pt,column{1}={leftsep=0pt},column{Z}={rightsep=0pt},hline{1,Z}={0.08em},hline{2,4,6}={0.05em}}
Exp. & Comparison & Datasets & Modality & Items & Calls & Models \\
\SetCell[r=2]{l} E5 & \SetCell[r=2]{l} Forecast methods & Caption-Occlusion~\cite{dsCaption}, Centering~\cite{dsCentering}, HEUCI~\cite{dsHEUCI} & Text & 60 & 7,008 & 8 \\
 & & Aesthetics~\cite{dsAesthetics}, ContextRef~\cite{dsContextRef}, Homepage~\cite{dsHomepage}, Kreiss~\cite{dsKreiss} & Image & 426 & 50,004 & 6 \\
\SetCell[r=4]{l} E6 & \SetCell[r=2]{l} Population ratings & AUTALIC~\cite{dsAutalic}, Caption-Occlusion~\cite{dsCaption}, Centering~\cite{dsCentering}, DHH Word Complexity~\cite{dsDHH}, HEUCI~\cite{dsHEUCI} & Text & 221 & 3,192 & 8 \\
 & & Aesthetics~\cite{dsAesthetics}, CanGPTs-Evaluate~\cite{dsCanGPTs}, CVD Figures~\cite{dsCVD}, Homepage~\cite{dsHomepage}, Kreiss~\cite{dsKreiss} & Image & 338 & 4,506 & 6 \\
 & \SetCell[r=2]{l} Group ratings & Caption-Occlusion~\cite{dsCaption}, Centering~\cite{dsCentering} & Text & 156 & 13,616 & 8 \\
 & & Aesthetics~\cite{dsAesthetics}, Kreiss~\cite{dsKreiss} & Image & 182 & 12,018 & 6 \\
\end{tblr}
\fi

\end{table*}

\subsection{Procedure}

Prior work has identified important problems of aggregation and averaging in data-driven personas~\cite{chapman2006personas,chapman2008quantitative,salminen2020ethics} and all of our previous experiments are similarly limited.
Prior work has used panels of simulated personas to estimate human response distributions~\cite{argyle2023one,aher2023simulate} and introduced the idea of directly asking an LLM for a distribution~\cite{meister2025distributional}.
Human responses can also be used to correct model estimates~\cite{krsteski-etal-2026-valid}.
In E5, we compare these ideas from prior work:
In \textit{direct} distribution prompting, we ask the model for the percentage of people expected to choose each rating option.
In \textit{profile-informed direct} prompting, we give the model the same ten profiles in one request for a population distribution.
In \textit{calibrated} prediction, we adjust the direct estimate using human ratings of other items.
In \textit{panel} prediction, we ask ten simulated profiles to provide a typical rating (\textit{single-rating panel}) and a range of possible ratings (\textit{range panel}).

An average persona can also conceal differences among the people it aims to represent~\cite{salminen2020ethics}.
In E6, we aim to examine whether models can reflect human disagreement:
whether the predicted distributions identify which items people disagree about and which items receive different ratings from different groups.

\subsubsection{E5 Procedure}
For calibration, we sample five ratings with replacement from the existing human responses of each of five other items (25 ratings in total) to adjust the model's predicted average rating and the spread of ratings for other items.
This numerical correction is based on direct distribution prompting.
Appendix~\ref{app:rq3-details} describes the correction and averaging procedure.
For the panel condition, we combine model responses in two ways: a \textit{single-rating panel} counts their typical ratings, while a \textit{range panel} gives equal probability to each rating option within a member's range and averages these distributions across members.
Profile-informed direct prompting includes the same ten profiles in one request for the same population's distribution, without supplying their generated ratings or human calibration data.

\subsubsection{E6 Procedure}
E6 uses direct distribution predictions to examine variation within a population and differences between groups.
We compare demographic and accessibility groups defined by age, country, gender, race, disability status, hearing level, or vision.
For each item, we compare the predicted and human mean ratings and standard deviations.
For group comparisons, we additionally subtract one group's mean rating from the other's to obtain a \textit{between-group difference}.
For example, an age gap of $-0.5$ means that the younger group rates the item 0.5 points lower than the older group.


\subsubsection{Data Scope}
Table~\ref{tab:datasets-rq3} maps datasets to these comparisons.
We ran eight models in text tasks and six in image tasks.
We only used one prompt phrasing in E5 due to the large number of LLM calls needed for constructing the panels.
E6 used two phrasings.

\subsection{Metrics}
To measure the accuracy of predicted probability \revdel{distribution,}\revadd{distributions,}
we report \textit{ranked probability score} (RPS), adapting the score for ordered categories~\cite{epstein1969ranked} to compare predicted and empirical human distributions.
At each rating threshold, we compare the predicted and human proportions at or below that rating, square the difference, and average across thresholds.
RPS is zero when the distributions match, and higher values indicate larger errors.
For example, assigning too much probability to high ratings increases the score even if the most likely rating is correct.

We also measure whether the model identifies which items receive higher mean ratings, produce greater disagreement, or have larger differences between groups.
We use Spearman correlations for mean ratings ($\rho_{\text{mean}}$), standard deviations ($\rho_{\text{disagreement}}$), mean ratings within each group ($\rho_{\text{within-group}}$), and between-group differences ($\rho_{\text{between-group}}$).
A correlation close to one indicates that the model and people order the items similarly, while a correlation close to zero indicates little agreement in that ordering.

\subsection{E5: Predicting Population Rating Distributions}\label{exp:5}

\begin{figure}[htbp]
\centering
\iflatexml
\begin{minipage}{399.563pt}\centering\lxAddClass{ltx_flex_cell}\includegraphics[width=399.563pt]{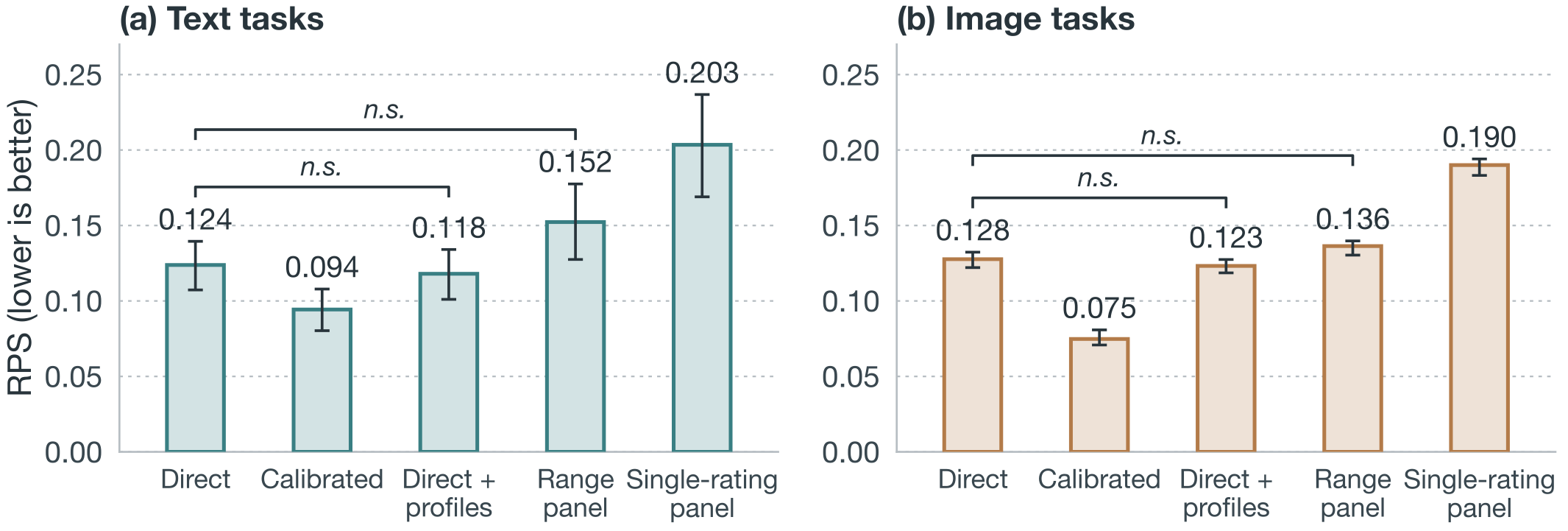}\end{minipage}
\else
\includegraphics[width=0.315\textwidth]{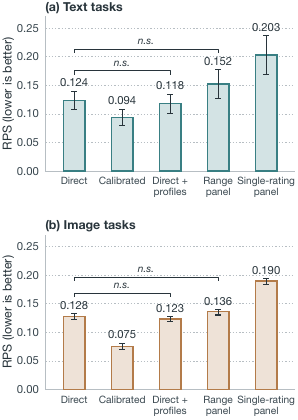}
\fi
\caption{E5. Error in predicting population rating distributions. Bars show ranked probability scores (RPS) with 95\% confidence intervals. Brackets mark nonsignificant differences (n.s.). All other pairs differ at $p<0.05$ after Holm correction for ten comparisons per modality.}
\Description{Two bar charts show direct, calibrated, profile-informed direct, range-panel, and single-rating-panel RPS with confidence intervals. Calibration has the lowest error in both modalities. Neither profile-informed direct prompting nor range panels differ significantly from direct prompting in either modality. Single-rating panels have higher error than direct prompting.}
\label{fig:population-forecasts}
\end{figure}

\begin{figure}[htbp]
\centering
\iflatexml
\begin{minipage}{600.000pt}\centering\lxAddClass{ltx_flex_cell}\includegraphics[width=600.000pt]{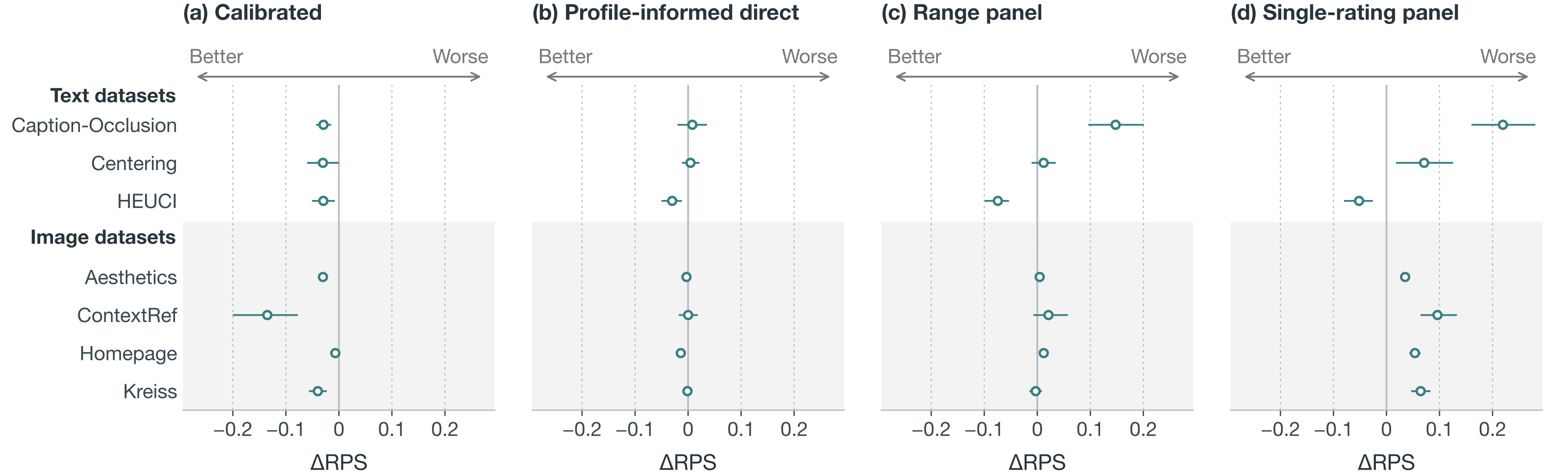}\end{minipage}
\else
\includegraphics[width=\columnwidth]{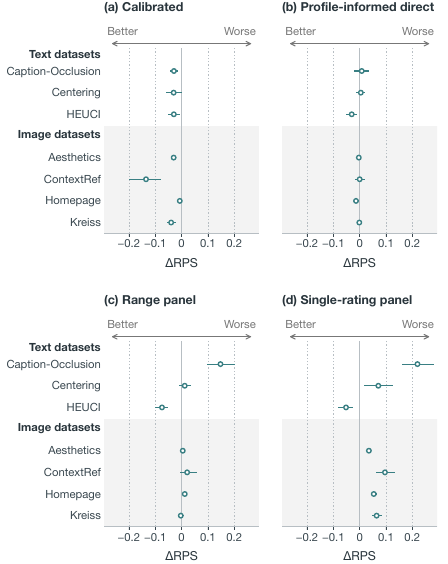}
\fi
\caption{E5. Changes in ranked probability score (RPS) for four distribution prediction methods relative to direct prompting. Negative values indicate more accurate predictions. Error bars indicate 95\% confidence intervals.}
\Description{Four aligned dot-and-whisker panels show changes in RPS for seven datasets, with zero centered on each axis. Negative values indicate lower error than direct prompting and positive values indicate higher error. Text and image datasets are labeled separately.}
\label{fig:distribution-dataset-effects}
\end{figure}

\begin{figure*}[ht]
\centering
\iflatexml
\begin{minipage}{600.000pt}\centering\lxAddClass{ltx_flex_cell}\includegraphics[width=600.000pt]{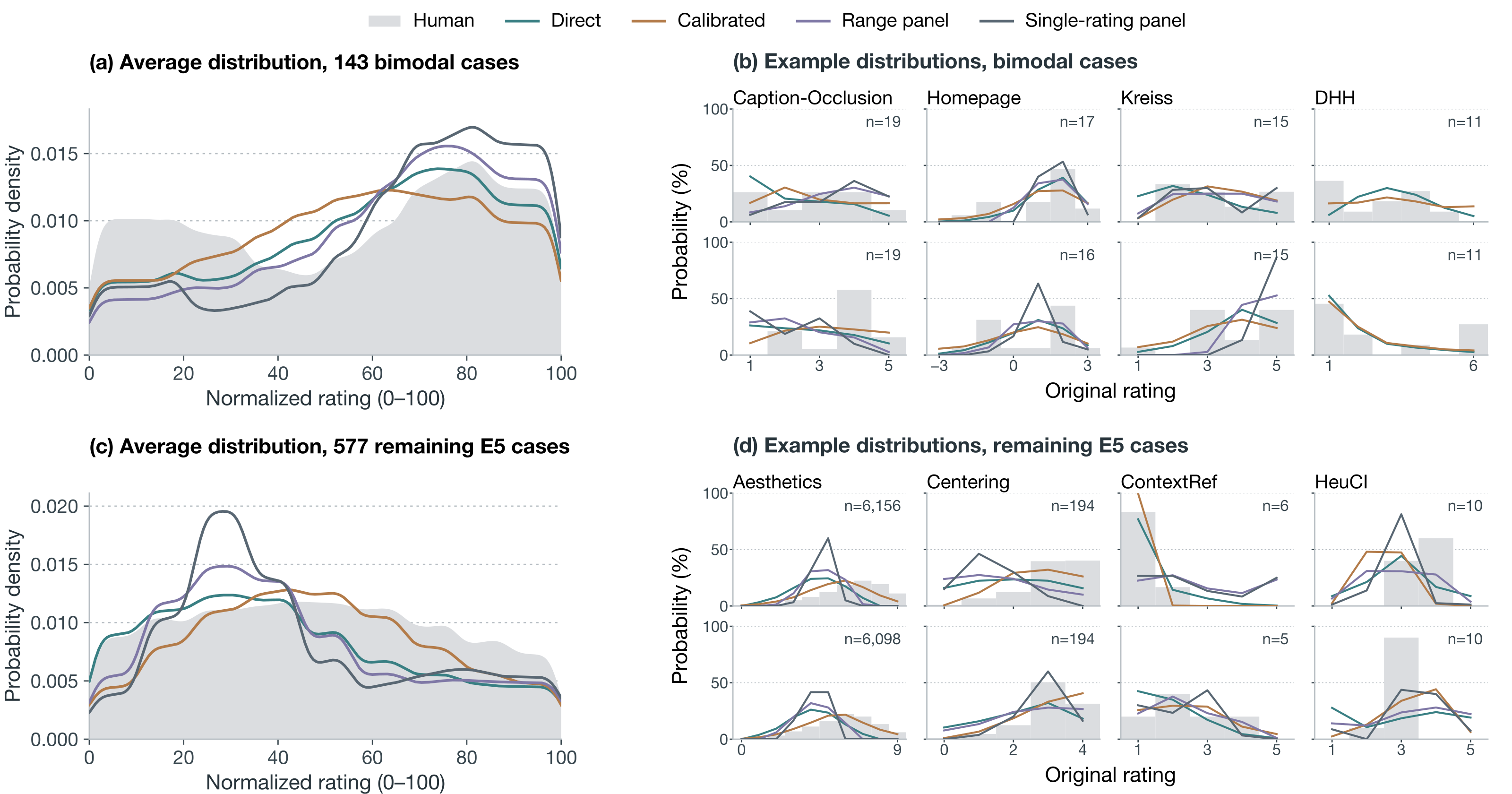}\end{minipage}
\else
\includegraphics[width=0.95\textwidth]{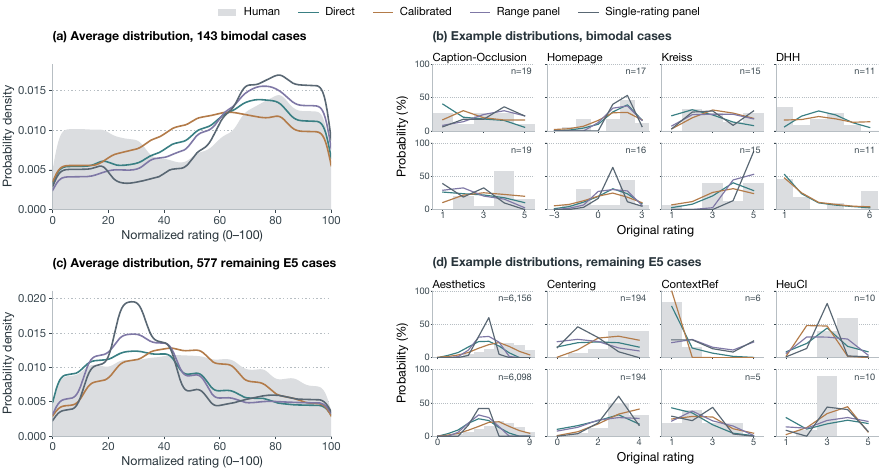}
\fi
\caption{E5. Average and example distributions for selected bimodal cases and remaining cases. Human ratings are shown in gray and lines show model estimates, normalized to 0--100, with Gaussian display smoothing.
$n$ is the number of human ratings. 
}
\Description{Four panels show average distributions for 143 bimodal cases and 577 remaining E5 cases, alongside eight examples for each set.}
\label{fig:e5-distribution-examples}
\end{figure*}

\subsubsection{Distribution Accuracy}
Figure~\ref{fig:population-forecasts} compares the ranked probability scores (RPS) for five prediction methods and a value closer to 0 indicates better distribution accuracy.
Calibrating with human ratings reduced RPS by 23.8\% on text tasks and 41.4\% on image tasks relative to direct prompting ($p=0.004$ and $p=0.003$, respectively).
Combining the ten-profile panels' single ratings increased RPS by 64.3\% on text tasks and 48.8\% on image tasks ($p=0.002$ and $p<0.001$, respectively).
Range panels had 23.0\% higher RPS on text tasks and 6.8\% higher RPS on image tasks, but neither difference was significant ($p=0.099$ and $p=0.058$, respectively).
Adding the ten profiles to direct prompting reduced RPS by 4.7\% on text tasks and 3.5\% on image tasks, but neither difference was significant ($p=0.37$ and $p=0.058$, respectively).
In both modalities, calibration also had lower error than both panels ($p=0.004$ for text and $p=0.003$ for images) and profile-informed direct prompting ($p=0.012$ for text and $p=0.003$ for images).
Figure~\ref{fig:distribution-dataset-effects} shows how each method's change in RPS relative to direct prompting varies across datasets.
Panel methods show larger variations between datasets, especially for text-based tasks.
Pairwise comparison results are available in Appendix~\ref{app:e5-details}.

\subsubsection{Qualitative Interpretation}
To further understand distribution accuracy under different tasks, we separately visualize bimodal distributions\footnote{We classified a distribution as clearly bimodal if it had \revadd{at least 10 ratings} and exactly two substantial peaks (each containing at least 10\% of the probability mass and reaching at least 25\% of the tallest peak), separated by at least two rating categories and 40\% of the normalized scale, with a valley no higher than half the smaller peak and at least 20\% of the probability mass on each side.}
and other distributions (mostly unimodal) in Figure~\ref{fig:e5-distribution-examples}.
On average, it might appear that some techniques can capture human agreement and disagreement because the overall shapes align.
However, when examining individual cases, we see that almost all distributions generated by the models are unimodal and they often do not or only partially align with people's opinions.
Of these \revdel{211}\revadd{143}\revnote{Meta-review (3): the text now matches the figure. We updated the count to include only 143 bimodal distributions with at least 10 ratings and predictions from every model. The single-rating panel rate is recomputed on these 143 (39 of 878 predictions).} sampled bimodal distribution items, only \revadd{the }single-rating panel generated \revdel{3.8\%}\revadd{4.4\%} bimodal predictions, while the other four techniques each generated less than 1\% bimodal predictions.

\begin{figure}[!htbp]
\centering
\iflatexml
\begin{minipage}{300.821pt}\centering\lxAddClass{ltx_flex_cell}\includegraphics[width=300.821pt]{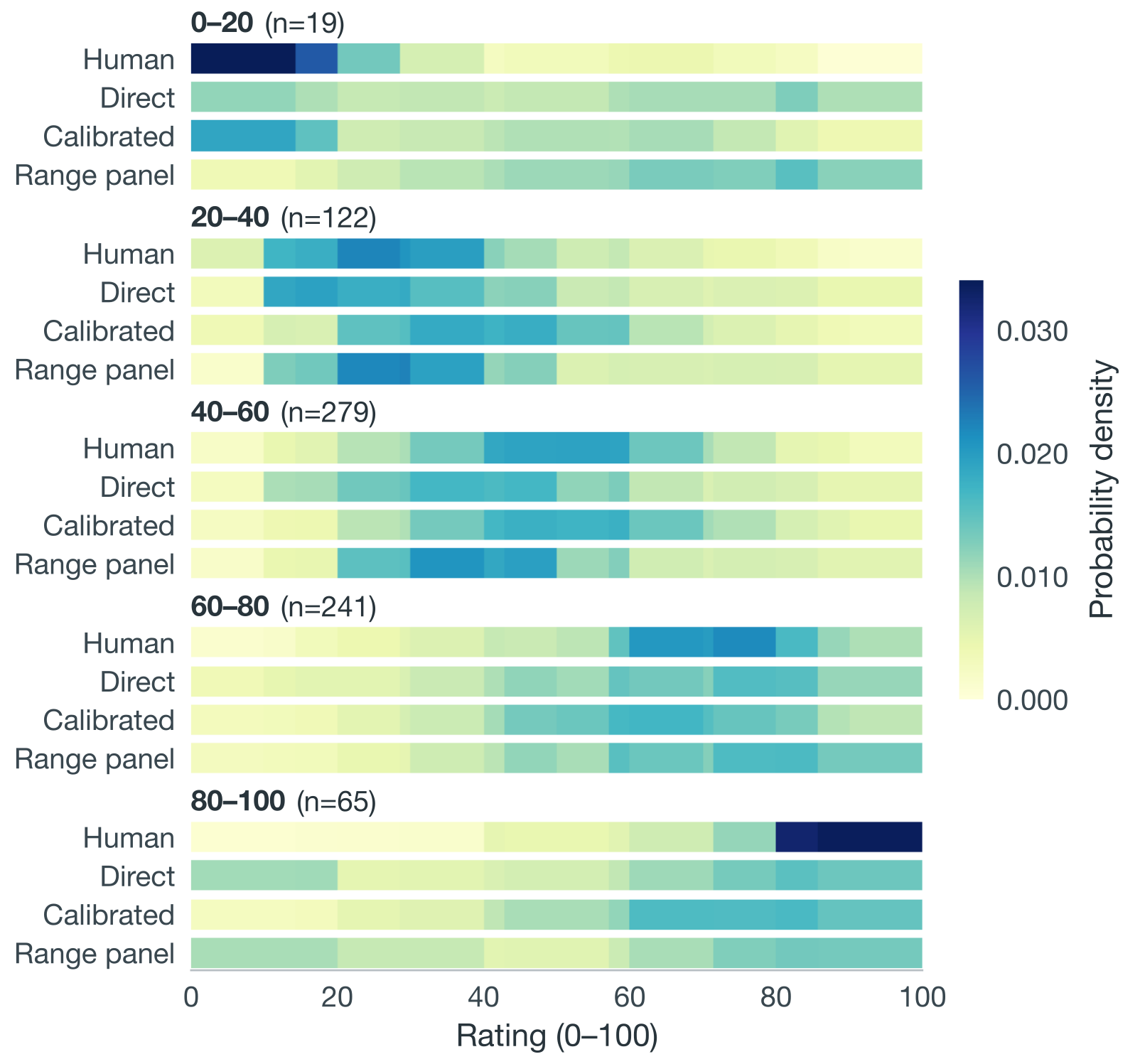}\end{minipage}
\else
\includegraphics[width=\columnwidth]{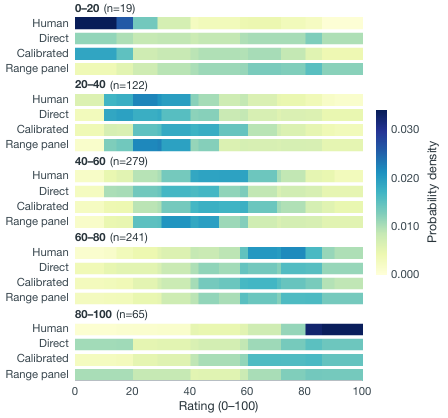}
\fi
\caption{E5. Human and predicted rating distributions grouped by human median rating. Rating scales are normalized to 0--100, with each rating category represented as an interval. Within each median bucket, distributions are averaged across test cases. Darker colors indicate higher probability density.}
\Description{Five median-rating buckets each contain four horizontal density strips for human ratings, direct predictions, calibrated predictions, and range panels. All strips use the same rating axis and color scale.}
\label{fig:median-distributions}
\end{figure}

Figure~\ref{fig:median-distributions} shows the distributions of human and model predicted ratings, grouped by human median rating, normalized to a 0--100 scale.
Overall, \revadd{the }calibrated distribution appears least noisy compared to the other two plotted techniques.
For items with median ratings under 20, calibration shifts the predictions toward lower ratings, but they remain more dispersed than the human distributions.
Calibrated predictions also align more closely with human ratings in the middle buckets.
For items with median ratings above 80, the model predictions remain more dispersed than the human distributions, and calibration only partially corrects this.

\subsubsection{Panel Member Differences}
We additionally examined the individual model outputs within a panel.
We found that the output errors are strongly correlated between panel members: the average correlation ($r$) between their prediction errors was 0.707 on text and 0.810 on image tasks.
Using design-effect adjustment~\cite{kerry1998intracluster}, we approximated the number of independent predictions with equivalent precision for the panel mean as $n_{\mathrm{eff}}=10/(1+9r)$.
We found that ten members provided the precision of only 1.36 effective predictions on text and 1.21 on images.
In other words, the nine additional model calls largely aligned with each other despite carrying different persona properties and provided very limited additional signal compared to one single model call.

\revdel{The simulated panels did not improve distribution accuracy over direct prompting in the combined comparisons, despite using ten prediction calls instead of one per item.
The shared errors in the panel member analysis also caution against treating additional profiles as independent observations.
Direct distribution prompting therefore provides a competitive baseline for these panel constructions, although this does not necessarily mean that the remaining errors are acceptable.
Additionally, using human ratings to correct a direct distribution prediction reduced distribution error by approximately 24--41\% across modalities.}\revnote{R1 (minor): Summary removed because the guidelines that follow restate it.}

\begin{figure*}[ht]
\centering
\iflatexml
\begin{minipage}{600.000pt}\centering\lxAddClass{ltx_flex_cell}\includegraphics[width=600.000pt]{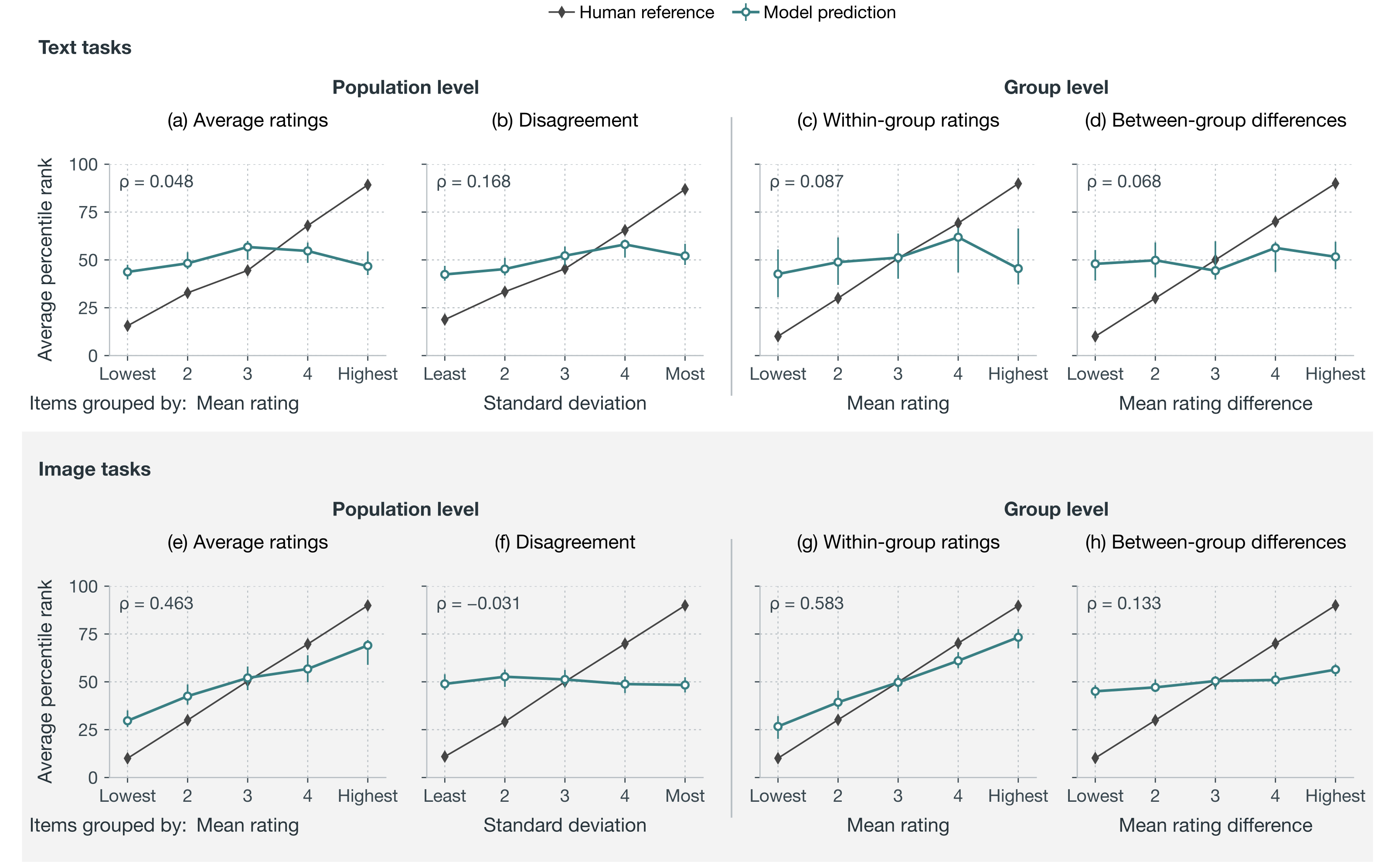}\end{minipage}
\else
\includegraphics[width=0.95\textwidth]{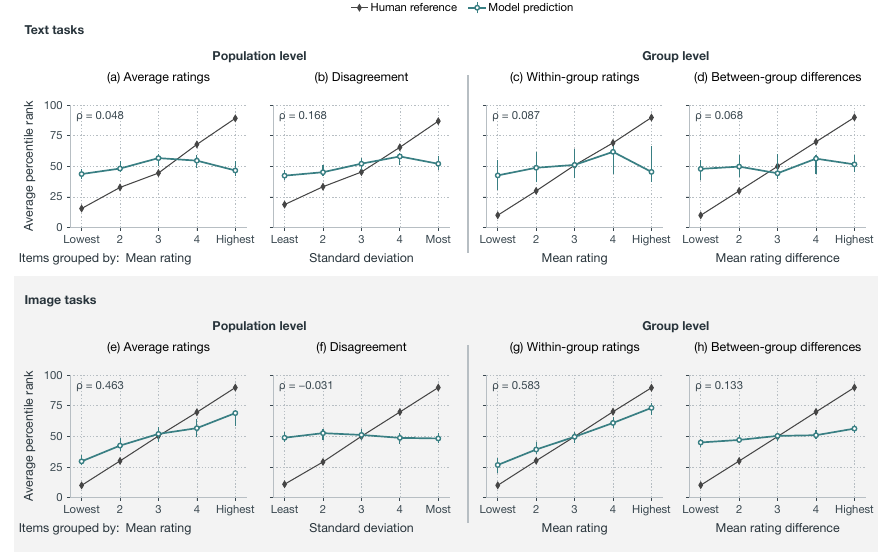}
\fi
\caption{E6. Comparison of model predictions and human ratings at the population and group levels. Points show mean percentile ranks for items grouped into quintiles by the human measure below each plot. A flat model line indicates little agreement with the human ordering. Error bars indicate 95\% confidence intervals.}
\Description{Eight panels compare human and predicted percentile ranks, with text tasks above a shaded image-task row. Population comparisons occupy the left two columns and group comparisons the right two. The human reference rises because it defines the item groups. Vertical error bars show 95 percent confidence intervals for the mean predicted percentile rank in each quintile. On image tasks, model ranks rise for average and within-group ratings but remain nearly flat for disagreement and between-group differences. Text-task model ranks follow the human ordering weakly.}
\label{fig:e6-human-model-agreement}
\end{figure*}

\subsection{E6: Modeling Human Agreements and Disagreements}\label{exp:6}

E5 compared the accuracy of model predicted distributions with human rating distributions.
In this experiment, we aim to explore how these predictions reflect human agreements or disagreements.
We use Spearman's $\rho$ to measure whether model rankings aligned with human rankings.
We examine two levels: the overall population and demographic and accessibility groups.
On the population level, $\rho_{\mathrm{mean}}$ measures agreement about which items receive \textit{higher average} ratings and $\rho_{\mathrm{disagreement}}$ measures agreement about which items produce \textit{more different} ratings.
On the group level, we similarly measure agreement ($\rho_{\text{within-group}}$) and disagreement ($\rho_{\text{between-group}}$).
Depending on the dataset, these groups are defined by age, country, gender, race, disability status, hearing level, or vision.

Figure~\ref{fig:e6-human-model-agreement} visualizes how model agreement and disagreement \revdel{varies}\revadd{vary} by modality on the population and group levels.
We estimated 95\% confidence intervals for mean predicted ranks by resampling items within each dataset 4,000 times and recomputing ranks and human-defined quintiles each time.
In this plot, a line that more closely follows the human reference suggests stronger alignment with \revdel{human,}\revadd{humans,} while a flat line suggests weaker alignment.
A relationship with $|\rho| < 0.10$ is often considered negligible, $|\rho| < 0.40$ weak, and $|\rho| < 0.70$ moderate~\cite{dancey2004satistics}.
Therefore, there are moderate correlations between model and average ratings on image tasks, but weak or negligible correlations between model and human disagreement and differences.
All correlations between model and human in text tasks are also weak or negligible.
Models provide little to no signal in predicting any human disagreement and differences across modalities.

\begin{figure*}[t]
\centering
\iflatexml
\begin{minipage}{600.000pt}\centering\lxAddClass{ltx_flex_cell}\includegraphics[width=600.000pt]{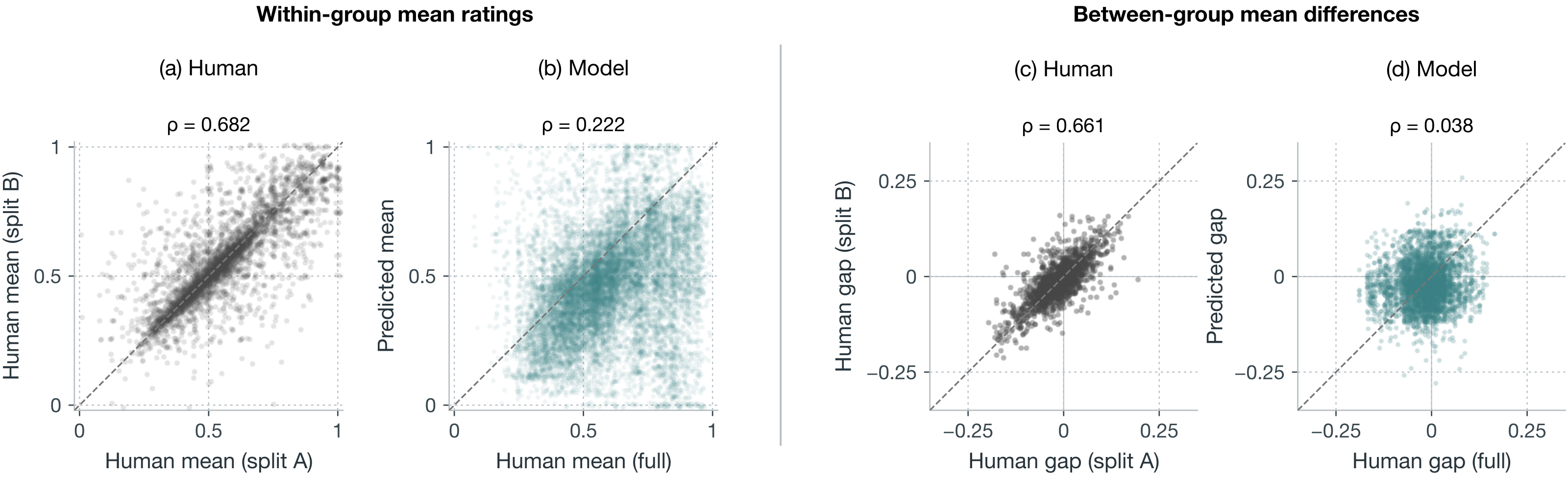}\end{minipage}
\else
\includegraphics[width=0.95\textwidth]{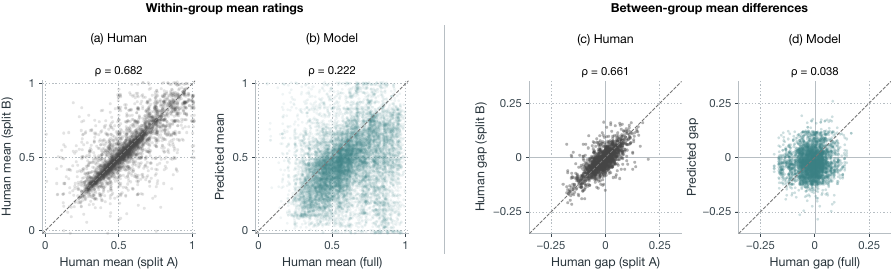}
\fi
\caption{E6. Within-group mean ratings (a, b) and differences between group means (c, d).
Panels (a, c) compare two random halves of the human responses.
Panels (b, d) compare model predictions with the corresponding means and differences based on all human responses.
Values are normalized to each dataset's rating scale. Dashed diagonals indicate exact agreement.}
\Description{Four scatter panels separated into mean-rating and group-difference pairs by a thin vertical line. Gray human split-half points tend to follow the identity line. Teal model points are more dispersed. The mean-rating panels report correlations of 0.682 for human split-halves and 0.222 for models, and the group-difference panels report 0.661 and 0.038. These summaries use different selected samples and weighting.}
\label{fig:human-model-means-and-gaps}
\end{figure*}

Figure~\ref{fig:human-model-means-and-gaps} visualizes the within- and between-group distribution characteristics.
In the human panels, each point compares the same item's group mean or between-group difference across two random halves of the human responses.
We included only groups or group gaps with at least moderate ($\rho>0.4$) split-half correlation\footnote{Split-half correlation is computed by randomly dividing human responses within each item and group into two halves, calculating each half's group means or between-group mean differences, and correlating these across items using Spearman's $\rho$. Selection uses the median raw correlation over 1,000 splits.}.
This resulted in 4,409 within-group \revdel{item-rating pairs and 1,569 between-group item-rating}\revadd{item--rating pairs and 1,569 between-group item--rating} pairs.
These within-group pairs correspond to 29,050 model predictions and the between-group pairs correspond to 9,984 predictions.
The visualization shows models' overall weak correlation with \revdel{human}\revadd{humans} when people's mean ratings are relatively consistent.
Models have almost no correlation with \revdel{human}\revadd{humans} on where people tend to disagree with people from another group.

\subsection{Guidelines from RQ3}
\label{sec:guidelines-rq3}

We answer RQ3 with four persona use guidelines derived from the experiment results.

\paragraph{G8: Use observed human ratings to correct predicted population rating distributions.}
In E5, correcting direct distributions with ratings of other items reduced distribution error by 23.8\% on text and 41.4\% on image tasks.
This correction uses human data rather than additional persona information.
Providing panel profiles did not significantly improve direct predictions in either modality, while calibration produced lower error in both modalities.
\revadd{Across datasets, calibration helped consistently on text datasets, but its benefit varied between image datasets. We report this variation in Appendix~\ref{app:meta}.}\revnote{R1: scopes G8 to what holds across datasets.}
\revdel{It does not establish that every model benefits or that the corrected distribution can replace collecting responses for the intended application.}\revnote{R1 (minor): sentence removed because G9 and Table~1 already make this point.}

\paragraph{G9: Do not treat responses from an LLM-based panel as independent participants, even if they are generated by different personas.}
In E5, the tested panel members shared prediction errors, and ten profiles did not improve combined distribution accuracy over direct prompting.
No model showed a significant improvement from either single-rating or range panels over direct prompting.

\paragraph{G10: Avoid inferring disagreement from simulated \texorpdfstring{\protect\revdel{ratings}\protect\revadd{rating}}{rating} distributions.}
E6 shows that, on image tasks, model predictions moderately agreed with human mean ratings.
However, in the comparisons on human disagreement and group differences, model–human rank correlations are all \revdel{near zero ($\rho<0.2$)}\revadd{weak ($\rho\leq0.18$)}.\revnote{R1: wording matches the model-level results (two correlations are weak but above zero).}
We therefore caution against decisions based on predicted demographic differences unless there is additional validation to suggest the model's effectiveness.

\paragraph{G11: Do not rely on model rankings to reflect human ratings of text items.} 
In E6, model predictions had weak correlations with human mean ratings on text tasks, both at the population level ($\rho=0.048$) and within groups ($\rho=0.087$).
Model ratings should therefore not be relied on to rank text items by expected human ratings without validation for the intended task.



\section{Discussion}
\label{sec:discussion}

Across our experiments, we identified a few important observations and recurring themes that reflect model capabilities and should the responsible use of persona-based techniques with LLMs.
The findings confirm existing understanding that models are not faithful \revdel{representation}\revadd{representations} of people, but also identify ways where using personas and human observations with an LLM can be effective.
In some cases, our results are not limited to using persona representations, for example, the benefits of calibration (G4, G8) and the difficulty of predicting human disagreement (G10).


\paragraph{LLMs are poor predictors of human differences, and this is difficult to overcome with persona-based prompting}
Differences among people's responses are often the reason to introduce personas into an evaluation, yet such differences were difficult for models to predict.
\revdel{For example, although personal history improved rating prediction accuracy, it did not significantly improving personal item \textit{ordering} over numerical correction.
Knowing a person's general rating tendency does not necessarily reveal how that person will respond to particular items.
We also found weak or negligible human-model correlation on disagreement and between-group differences.}
Our results show that model ratings can match typical responses without capturing the full range of human responses~\cite{santurkar2023opinions}, and provide further evidence that models can flatten differences within and between groups~\cite{wang2025flatten}.
\revdel{We observed the same effect in the overall average distribution versus individual item distribution comparison, where models generally aligned with the average distribution, even for bimodal distributions, but they lack almost any resemblance on individual items.}
Sufficient evaluation on a persona technique is required, and \revadd{practitioners should }avoid treating favorable aggregate measures as evidence of understanding users~\cite{jacobs2021measurement}.

\paragraph{Richer descriptions shift model decision thresholds, but introduce little additional predictive power}
In our experiments, models captured persona signal in prompting, regardless of relevance to the task, as an instruction to change \revdel{its}\revadd{their} decision thresholds.
\revdel{For example, personas and relevant needs both lowered the decision criterion, catching more problems while producing more false positives.
Our other experiments raise a related question about the value of further elaborating a representation.
Generated explanations did not improve predictions from the same history records, although rationale scaffolds have shown benefits on other tasks~\cite{joshi2025rationalization}.
Ten-profile panels likewise did not outperform a simple prompt asking for a distribution, and their members' strong correlation caution against interpreting them as independent signals.}
Across our experiments, more complex methods did not consistently improve prediction accuracy.
This was evident in comparisons involving persona prompting, generated explanations, and simulated persona panels.
Practitioners should therefore empirically verify the benefits of adding contextual information or increasing method complexity.

\paragraph{Human observations can anchor model predictions}
\revdel{Our results in RQ2 and RQ3 show that correcting with population or a person's past observations improved prediction accuracy.}
\revdel{These findings support}\revadd{Our RQ2 and RQ3 results support} using observations to guide simulation, consistent with the benefits of grounding agents in individual self-reports~\cite{park2026selfreports}.
Such anchoring \revdel{effect}\revadd{effects} can largely be achieved with simple numerical corrections, such as shifting the mean.
\revdel{Therefore, consistent with the above point, we again}\revadd{We} recommend considering simpler methods first, before attempting alternative prompting strategies that can be more costly, less explainable, and potentially more biased. 

\paragraph{Personas can support \texorpdfstring{\protect\revdel{hypotheses}\protect\revadd{hypothesis}}{hypothesis} generation}
The additional problems detected in RQ1 suggest a useful role for personas in identifying questions to investigate, even though their outputs should not be considered evidence of a person's experience.
A generated concern about complex wording, for example, could motivate testing comprehension with the relevant readers.
This use builds on personas' value for communicating and organizing design concerns~\cite{matthews2012personas}.

\begin{revblock}
\paragraph{Differences between text and image modalities}
Even though current vision language models provide unified support for image and text inputs, we observe inconsistent persona effects in some prompting techniques and tasks.
There are benefits only seen in text tasks: the lower rating error from few-shot history (G5) and the advantage of LLM methods over non-LLM baselines (G4, G5).
But there are drawbacks only seen in text tasks, too: the increased ranking error (G5) and the misalignment of model-predicted rankings (G11).

\end{revblock}

\begin{revblock}
\section{Limitations and Future Work}
\label{sec:limitations}

We note the following limitations regarding our experiments and data.
(1)~Our results come from eight models queried with default settings, so other models, settings, or model versions may produce different results.
(2)~Our evaluation depends on the reference labels from public datasets.
However, the references themselves can be imperfect.
Our reported model errors are measured against each dataset's reference labels, so a false positive could be a problem that raters did not report.\revnote{R1 (minor): reference-label validity.}
(3)~Because the datasets are public, they may have been part of the models' training data.
(4)~We only involved text and image modalities, so multimodal inputs that include audio or video are still to be explored.
Our guidelines should be applied to other modalities with caution, given the differences we observed between text and image tasks.
\revnote{Meta-review (2), R2 (point 1): all limitations collected in one section. Models and settings, training data, structured tasks.}

\end{revblock}

Although our experiments focus on structured judgment tasks, the risks and mitigation strategies they reveal may inform more complex persona applications.
Still, there is room to validate and extend these findings across more participants, task scenarios, model families, and interactive environments.
For example, with longitudinal datasets~\cite{xu2022globem,laporte2023laureate,guo2025social}, future work could examine how the usefulness of history changes over time and the benefits and risks of persistent personas.
Studies with interactive LLM agents (e.g., \cite{zhong2026taskaudit, gao2026trainingcua} could examine how persona information shapes actions during a task, whether errors or biases compound over time, and whether \revdel{people}\revadd{human} involvement can help agents correct mistaken assumptions.
Future work can also investigate how disclosure of simulated identities and anthropomorphic presentation affect expectations and reliance.

Although all 11 guidelines are empirically grounded, we have not evaluated their effectiveness in practice.
An important next step is to evaluate the guidelines with practitioners in terms of understandability, coverage, effectiveness, and whether the guidelines help them recognize the need for additional human data.

\section{Conclusion}
\label{sec:conclusion}

In this work, we examined persona-based evaluation through six experiments across \revdel{25}\revadd{27} datasets, synthesized the findings into 11 guidelines, and presented \revdel{rational}\revadd{a rationale} for each guideline based in experimental results.\revnote{R1, R3: dataset count corrected (27 everywhere).}\revnote{Meta-review (2), R2 (point 1): conclusion now a separate section after Limitations, with the text moved unchanged.}
Personas and relevant needs helped detect user-dependent problems, while observed human responses improved individual-rating and population-distribution predictions.
However, we did not observe better personal item ordering, nor did LLMs predict any disagreements or group differences.
Elaborating personas through generated explanations or panels also did not consistently provide additional predictive value.
These findings provide an empirical basis for deciding what information to supply and what conclusions model outputs can support.
They suggest personas' potential usefulness in directing investigation and prediction when grounded in human observations, but also call for empirical evidence especially when human differences and disagreements are being examined.


\begin{acks}
We thank Longjie Guo at the University of Washington for discussions about the need for these guidelines, Shaun K. Kane at Google for feedback on initial results, and Qingyang Wan at Tsinghua University for suggestions on presentation.

This work was supported in part by Google.org.
Any opinions, findings, conclusions or recommendations expressed in our work are those of the authors and do not necessarily reflect those of any supporter.
\end{acks}



\bibliographystyle{ACM-Reference-Format}
\bibliography{reference,a11y}

\appendix

\section{Dataset Search and Characteristics}
\label{app:search}

\subsection{Search Expressions and Source-Specific Filters}
We used the following six search queries in databases.
\\

\begingroup
\footnotesize
\noindent\textbf{ACM Digital Library: abstract search.}
\begin{verbatim}
Abstract:((dataset OR benchmark OR corpus OR annotated)
 AND (accessibility OR "screen reader" OR "design critique"
      OR "image description" OR "dark pattern" OR "low vision"
      OR "alt text" OR "caption quality" OR ableism
      OR "intellectual disability" OR "cognitive accessibility"
      OR "easy read" OR WCAG)
 AND (evaluation OR assessment OR audit OR critique
      OR detection OR rating OR judgment))
Filters: publication year 2018-2026;
         CCS concept = Human-centered computing
\end{verbatim}

\noindent\textbf{Web of Science: topic search.}
\begin{verbatim}
TS=((dataset OR benchmark OR corpus OR annotated)
 AND ("web accessibility" OR "digital accessibility"
      OR "mobile accessibility" OR "accessibility evaluation"
      OR "accessibility guidelines" OR "accessibility barriers"
      OR "accessibility issues" OR "screen reader" OR "alt text"
      OR "alternative text" OR "image description" OR "low vision"
      OR "blind users" OR "visually impaired" OR "dark pattern"
      OR "deceptive design" OR "design critique" OR WCAG OR ableism
      OR "cognitive accessibility" OR "intellectual disability"
      OR "text simplification" OR "lexical simplification"
      OR "caption quality" OR "easy read")
 AND (evaluation OR assessment OR audit OR critique
      OR detection OR rating OR judgment))
AND PY=(2018-2026)
\end{verbatim}

\noindent\textbf{IEEE Xplore: proximity search.}
\begin{verbatim}
("dataset" OR "benchmark" OR "corpus" OR "annotated")
NEAR/15
("accessibility" OR "design critique" OR "image description"
 OR "dark pattern" OR "low vision" OR "alt text" OR "caption quality"
 OR "ableism" OR "cognitive accessibility" OR "WCAG")
Filter: publication year 2018-2026
\end{verbatim}

\noindent\textbf{OpenAlex: agent/interface benchmarks.}
\begin{verbatim}
("web agent" OR "GUI agent" OR "computer-use agent"
 OR "device-control agent" OR "screen question answering"
 OR "UI understanding" OR "screen understanding")
AND (benchmark OR dataset OR environment)
AND (task OR navigation OR "task completion" OR "success rate"
     OR "functional correctness")
API field: search; publication year 2018-2026; page cap 40
\end{verbatim}

\noindent\textbf{OpenAlex: usability evaluation.}
\begin{verbatim}
("usability evaluation" OR "usability testing" OR "usability study"
 OR "usability assessment" OR "usability inspection"
 OR "heuristic evaluation" OR "system usability scale"
 OR "perceived usability" OR "usability issues" OR "usability problems"
 OR "user experience evaluation" OR "UX evaluation" OR "design critique"
 OR "usability score" OR "usability rating")
AND (dataset OR benchmark OR corpus OR annotated)
API field: title_and_abstract.search;
publication year 2018-2026; page cap 60
\end{verbatim}
\endgroup

\subsection{Filtering Rules and Screening Categories}
Before \revdel{LLM-assessment, we apply}\revadd{LLM assessment, we applied} a rule-based pre-filter that matched keywords and phrases in titles and abstracts.
After removing records flagged as already known, it excluded matches to off-scope patterns, such as clinical applications, translation models, and surveys, or records without data-resource terminology.
The filter retained records containing both human-judgment and disability terminology despite these exclusion matches.
Duplicate records were merged by normalized DOI, or normalized title when no DOI was available.

The LLM rubric assigned \textit{include}, \textit{supplementary} (partial coverage), \textit{adjacent} (related but without a usable dataset), or \textit{out}.
Include and supplementary verdicts advanced to manual assessment.
Filtering scripts and prompts are included in the Supplementary Materials.

\subsection{Dataset Characteristics}
\label{app:data-characteristics}
Table~\ref{tab:dataset-search-characteristics} identifies the characteristics of the final \revdel{25}\revadd{27} datasets.\revnote{R1, R3: dataset count corrected.}
Demographic attributes identify the attributes included in the dataset itself.
Some datasets may additionally possess other attributes, such as those where all participants used screen readers.

\begin{table*}[tp]
\centering
\caption{Discovery sources and characteristics of the 27 datasets used in E1--E6.}\label{tab:dataset-search-characteristics}
\setstretch{1}
\fontsize{7}{9}\selectfont
\setlength{\tabcolsep}{2.1pt}
\renewcommand{\arraystretch}{1.29}
\begin{tabular}{@{}p{.027\linewidth}
 >{\raggedright\arraybackslash}p{.109\linewidth}
 >{\raggedright\arraybackslash}p{.124\linewidth}
 >{\raggedright\arraybackslash}p{.181\linewidth}
 >{\raggedright\arraybackslash}p{.053\linewidth}
 >{\raggedright\arraybackslash}p{.088\linewidth}
 >{\raggedright\arraybackslash}p{.135\linewidth}
 >{\raggedright\arraybackslash}p{.160\linewidth}
 >{\raggedright\arraybackslash}p{.056\linewidth}@{}}
\toprule
ID & Dataset & Discovery source & Domain and task & Modality & Response & Human data granularity & Demographic attributes & Exps. \\
\midrule
\rowcolor{black!5}
D1 & Ads-Inaccessibility~\cite{dsAds} & OpenAlex citation search & Accessibility: advertisement accessibility violations & Text & Binary & Item-level labels & --- & E1 \\
D2 & Aesthetics~\cite{dsAesthetics} & ACM Digital Library & Visual design: aesthetic ratings & Image & Ordinal (0--9) & Individual-level, linked across items & Age, country, gender, education & E3--E6 \\
\rowcolor{black!5}
D3 & Alttext-ITStrained~\cite{dsAlttext} & ACM Digital Library & Accessibility: photo quality problems & Image & Binary & Item-level labels & --- & E1 \\
D4 & AUTALIC~\cite{dsAutalic} & Seed set & Accessibility: ableism judgments and distributions & Text & Binary, categorical (3) & Individual responses, unlinked across items & --- & E1, E6 \\
\rowcolor{black!5}
D5 & CanGPTs-Evaluate~\cite{dsCanGPTs} & OpenAlex usability search & Visual design: design rating distributions & Image & Ordinal (1--10), categorical (5) & Individual responses, unlinked across items & --- & E6 \\
D6 & Caption-Occlusion~\cite{dsCaption} & ACM Digital Library & Accessibility: screen-region importance & Text & Ordinal (1--5) & Individual-level, linked across items & Hearing severity, gender, race or ethnicity & E3--E6 \\
\rowcolor{black!5}
D7 & Centering~\cite{dsCentering} & OpenAlex usability search & Interface use: usability responses & Text & Ordinal (0--4) & Individual-level, linked across items & Age, education, disability status, gender & E5--E6 \\
D8 & ContextRef~\cite{dsContextRef} & Seed set & Accessibility: description acceptability and ratings & Image and text & Binary, ordinal (1--5) & Individual-level, linked across items & --- & E1, E5 \\
\rowcolor{black!5}
D9 & CVD Figures~\cite{dsCVD} & ACM Digital Library & Accessibility: figure accessibility judgments and ratings & Image & Binary, ordinal (0--2) & Individual-level, linked across items & Color-vision status & E1, E3--E4, E6 \\
D10 & Dark Patterns~\cite{dsDarkPatterns} & IEEE Xplore & Interface use: presence of dark patterns & Text & Binary & Item-level labels & --- & E1 \\
\rowcolor{black!5}
D11 & DHH Word Complexity~\cite{dsDHH} & ACL Anthology & Accessibility: word-complexity ratings & Text & Ordinal (1--6) & Individual-level, linked across items & Deaf or hard-of-hearing sample & E3--E4, E6 \\
D12 & Dont-Click-RUC~\cite{dsRUC} & OpenAlex agent/interface search & Interface use: correct click target & Image and text & Binary correctness & Objective reference answers & --- & E2 \\
\rowcolor{black!5}
D13 & EASIER~\cite{dsEasier} & Seed set & Accessibility: target-word complexity & Text & Binary & Item-level labels & --- & E1 \\
D14 & HEUCI~\cite{dsHEUCI} & OpenAlex usability search & Interface use: heuristic-evaluation rating distributions & Text & Ordinal (1--5) & Individual rating patterns, unlinked across items & --- & E5--E6 \\
\rowcolor{black!5}
D15 & Homepage~\cite{dsHomepage} & OpenAlex usability search & Interface use: homepage ratings and distributions & Image & Ordinal ($-3$ to 3) & Individual-level, linked across items & Age, country, gender, occupation & E3--E6 \\
D16 & Kreiss~\cite{dsKreiss} & Seed set & Accessibility: image-description ratings & Image and text & Binary, ordinal (1--5) & Individual-level, linked across items & Blind or low-vision versus sighted status & E1, E3--E6 \\
\rowcolor{black!5}
D17 & Mind2Web~\cite{dsMind2Web} & Seed set & Interface use: correct target element & Text & Binary correctness & Objective reference answers & --- & E2 \\
D18 & MUIAnno~\cite{dsMUIAnno} & OpenAlex agent/interface search & Interface use: correct interface answer & Image and text & Binary correctness & Expert-consensus reference answers & --- & E2 \\
\rowcolor{black!5}
D19 & Persona2Web-objective~\cite{dsPersona2Web} & OpenAlex agent/interface search & Interface use: correct objective answer & Text & Binary correctness & Objective reference answers & --- & E2 \\
D20 & SlideAudit~\cite{dsSlideAudit} & ACM Digital Library & Visual design: slide design deficiencies & Image & Binary & Item-level labels & --- & E1 \\
\rowcolor{black!5}
D21 & Tabular Accessibility~\cite{dsTabular} & Web of Science & Accessibility: table accessibility problems & Text & Binary & Item-level labels and objective references & --- & E1 \\
D22 & VizWiz-Captions~\cite{dsVizWizCaptions} & Seed set & Accessibility: caption quality & Image and text & Binary & Individual annotations, unlinked across items & --- & E1 \\
\rowcolor{black!5}
D23 & VizWiz-LF~\cite{dsVizWizLF} & Seed set & Accessibility: question answerability & Image and text & Binary & Individual responses, unlinked across items & --- & E1 \\
D24 & WebArena~\cite{dsWebArena} & Seed set & Interface use: correct task response & Text & Binary correctness & Objective reference answers & --- & E2 \\
\rowcolor{black!5}
D25 & What Makes a Visualization Memorable~\cite{dsMemorability} & ACM Digital Library & Visual design: high versus low memorability & Image & Binary from aggregate score & Aggregate responses only & --- & E1 \\
D26 & POPQUORN Offensiveness~\cite{dsPOPQUORN} & Additional dataset known to authors & Text judgments: offensiveness ratings & Text & Ordinal (1--5) & Individual-level, linked across items & Age, education, gender, occupation, race or ethnicity & E3 \\
\rowcolor{black!5}
D27 & POPQUORN Politeness~\cite{dsPOPQUORN} & Additional dataset known to authors & Text judgments: politeness ratings & Text & Ordinal (1--5) & Individual-level, linked across items & Age, education, gender, occupation, race or ethnicity & E3 \\
\bottomrule
\end{tabular}
\end{table*}

\section{Supplementary Results}
\label{app:rq1-details}\label{app:e3-details}\label{app:e5-details}
Tables~\ref{tab:e1} and~\ref{tab:e1-sensitivity-modality} report E1 contrasts (Figure~\ref{fig:e1-overview}).
Table~\ref{tab:history-conditional} reports E3 errors by history length (Figure~\ref{fig:history-length-combined}).
Table~\ref{tab:e5-v2-pairwise} reports pairwise differences in RPS between E5 methods (Figure~\ref{fig:population-forecasts}).

\begin{table*}[tp]
\centering\small\setstretch{1}
\caption{E1. Comparing prompt framing and need relevance on user-dependent tasks.}\label{tab:e1}\label{tab:experiments-matched-e2}
\setlength{\tabcolsep}{3pt}\renewcommand{\arraystretch}{1.12}
\begin{tabular*}{\textwidth}{@{\extracolsep{\fill}}l*{13}{r}@{}}
\toprule
& \multicolumn{3}{c}{Error rate} & \multicolumn{3}{c}{False positive rate} & \multicolumn{3}{c}{False negative rate} & \multicolumn{2}{c}{Sensitivity} & \multicolumn{2}{c}{Criterion} \\
\cmidrule(lr){2-4}\cmidrule(lr){5-7}\cmidrule(lr){8-10}\cmidrule(lr){11-12}\cmidrule(l){13-14}
Contrast & $\Delta$ER (pp) & \% & $p$ & $\Delta$FPR (pp) & \% & $p$ & $\Delta$FNR (pp) & \% & $p$ & $\Delta d^{\prime}$ & $p$ & $\Delta c$ & $p$ \\
\midrule
\multicolumn{14}{@{}l}{\textit{Framing}} \\
\hspace{1em}Need -- neutral & \cellcolor{significantgreen}\(-2.60\) & \cellcolor{significantgreen}\(-8.4\) & \cellcolor{significantgreen}\(<0.001\) & \cellcolor{significantgreen}\(3.97\) & \cellcolor{significantgreen}\(+15.0\) & \cellcolor{significantgreen}\(<0.001\) & \cellcolor{significantgreen}\(-8.42\) & \cellcolor{significantgreen}\(-20.4\) & \cellcolor{significantgreen}\(<0.001\) & \(0.103\) & \(0.13\) & \cellcolor{significantgreen}\(-0.241\) & \cellcolor{significantgreen}\(<0.001\) \\
\hspace{1em}Persona -- neutral & \cellcolor{significantgreen}\(-2.74\) & \cellcolor{significantgreen}\(-8.9\) & \cellcolor{significantgreen}\(<0.001\) & \cellcolor{significantgreen}\(4.94\) & \cellcolor{significantgreen}\(+18.6\) & \cellcolor{significantgreen}\(<0.001\) & \cellcolor{significantgreen}\(-11.57\) & \cellcolor{significantgreen}\(-28.0\) & \cellcolor{significantgreen}\(<0.001\) & \cellcolor{significantgreen}\(0.163\) & \cellcolor{significantgreen}\(0.043\) & \cellcolor{significantgreen}\(-0.298\) & \cellcolor{significantgreen}\(<0.001\) \\
\hspace{1em}Need -- persona & \(0.15\) & \(+0.5\) & \(0.78\) & \(-0.97\) & \(-3.1\) & \(0.42\) & \(3.14\) & \(+10.6\) & \(0.083\) & \(-0.060\) & \(0.51\) & \(0.057\) & \(0.13\) \\
\midrule
\multicolumn{14}{@{}l}{\textit{Need relevance}} \\
\hspace{1em}Need -- irrelevant & \cellcolor{significantgreen}\(-3.21\) & \cellcolor{significantgreen}\(-10.2\) & \cellcolor{significantgreen}\(<0.001\) & \(1.42\) & \(+4.9\) & \(0.24\) & \cellcolor{significantgreen}\(-7.09\) & \cellcolor{significantgreen}\(-17.7\) & \cellcolor{significantgreen}\(<0.001\) & \cellcolor{significantgreen}\(0.184\) & \cellcolor{significantgreen}\(0.002\) & \cellcolor{significantgreen}\(-0.175\) & \cellcolor{significantgreen}\(<0.001\) \\
\hspace{1em}Irrelevant -- neutral & \(0.61\) & \(+2.0\) & \(0.24\) & \cellcolor{significantgreen}\(2.54\) & \cellcolor{significantgreen}\(+9.6\) & \cellcolor{significantgreen}\(0.001\) & \(-1.33\) & \(-3.2\) & \(0.24\) & \(-0.081\) & \(0.18\) & \cellcolor{significantgreen}\(-0.067\) & \cellcolor{significantgreen}\(0.005\) \\
\bottomrule
\end{tabular*}
\par\smallskip
\begin{minipage}{\textwidth}
\footnotesize
Changes in error rates are in percentage points (pp) and relative percentages (\%).
Changes in sensitivity and criterion are in SD units. Negative $\Delta d^{\prime}$ indicates lower sensitivity. Negative $\Delta c$ indicates a lower threshold for flagging errors.
Green marks adjusted $p<0.05$. \revadd{Table~S1 in the supplementary material reports 95\% confidence intervals.}\revtag{R2}
\end{minipage}
\end{table*}

\begin{table}[ht]
  \centering
  \small
\setstretch{1}
\caption{E1. Changes in sensitivity by modality.}\label{tab:e1-sensitivity-modality}
\small\setlength{\tabcolsep}{4pt}\renewcommand{\arraystretch}{1.1}
\experimenttable{\begin{tabular}{@{}lrr!{\hspace{0.75em}}rr@{}}\toprule
Contrast & Text $\Delta d^{\prime}$ & $p$ & Image $\Delta d^{\prime}$ & $p$ \\\midrule
\hspace{1.2em}Need -- neutral & \(0.120\) & \(0.43\) & \(0.092\) & \(0.36\) \\
\midrule
\hspace{1.2em}Persona -- neutral & \cellcolor{significantgreen}\(0.178\) & \cellcolor{significantgreen}\(0.007\) & \(0.154\) & \(0.36\) \\
\midrule
\hspace{1.2em}Need -- persona & \(-0.058\) & \(0.58\) & \(-0.062\) & \(0.44\) \\
\bottomrule\end{tabular}}
\iflatexml
\setlength{\experimentnoteswidth}{\linewidth}
\else
\ifdim\wd\experimentbox>\textwidth\resizebox{\textwidth}{!}{\usebox{\experimentbox}}\else\usebox{\experimentbox}\fi
\setlength{\experimentnoteswidth}{\wd\experimentbox}
\ifdim\experimentnoteswidth>\textwidth\setlength{\experimentnoteswidth}{\textwidth}\fi
\fi
\par\smallskip\noindent\begin{minipage}{\experimentnoteswidth}
\footnotesize\raggedright
Green marks adjusted $p<0.05$. \revadd{Table~S1 in the supplementary material reports 95\% confidence intervals.}\revtag{R2}
\end{minipage}
\end{table}

\begin{table*}[ht]
\centering\small\setstretch{1}
\caption{E3. Rating and ranking errors by history length \revadd{for the same 200 people per modality as in Section~\ref{exp:3}}.\revtag{R1, R3}}\label{tab:history-conditional}
\setlength{\tabcolsep}{4pt}\renewcommand{\arraystretch}{1.08}
\experimenttable{\begin{tabular}{@{}lrrrrrrrrr@{}}\toprule
& \multicolumn{5}{c}{Normalized mean absolute error, nMAE $\downarrow$} & \multicolumn{4}{c}{Pairwise ranking error, PRE (\%) $\downarrow$} \\
\cmidrule(lr){2-6}\cmidrule(l){7-10}
History items & Calibrated & Few-shot & $\Delta$nMAE & \% & $p$ & Calibrated & Few-shot & $\Delta$PRE & $p$ \\\midrule
\multicolumn{10}{@{}l}{\textit{Text tasks}} \\
\midrule
\hspace{1.2em}0 (Neutral) & \(0.222\) & \(0.222\) & -- & -- & -- & \(20.4\) & \(20.4\) & -- & -- \\
\hspace{1.2em}25-rating correction & \(0.211\) & -- & -- & -- & -- & \(20.7\) & -- & -- & -- \\
\hspace{1.2em}Full population & \(0.207\) & -- & -- & -- & -- & \(20.7\) & -- & -- & -- \\
\hspace{1.2em}1 & \cellcolor{significantgreen}\(0.196\) & \(0.207\) & \(+0.012\) & \(+6.1\) & \(0.014\) & \cellcolor{significantgreen}\(21.4\) & \(25.7\) & \(+4.28\) & \(<0.001\) \\
\hspace{1.2em}5 & \(0.185\) & \(0.189\) & \(+0.004\) & \(+1.9\) & \(0.50\) & \cellcolor{significantgreen}\(21.1\) & \(26.6\) & \(+5.66\) & \(<0.001\) \\
\hspace{1.2em}12 & \(0.183\) & \(0.173\) & \(-0.009\) & \(-5.2\) & \(0.15\) & \cellcolor{significantgreen}\(21.0\) & \(24.5\) & \(+3.69\) & \(0.006\) \\
\midrule
\multicolumn{10}{@{}l}{\textit{Image tasks}} \\
\midrule
\hspace{1.2em}0 (Neutral) & \(0.321\) & \(0.321\) & -- & -- & -- & \(42.4\) & \(42.4\) & -- & -- \\
\hspace{1.2em}25-rating correction & \(0.248\) & -- & -- & -- & -- & \(42.4\) & -- & -- & -- \\
\hspace{1.2em}Full population & \(0.245\) & -- & -- & -- & -- & \(42.4\) & -- & -- & -- \\
\hspace{1.2em}1 & \cellcolor{significantgreen}\(0.236\) & \(0.283\) & \(+0.047\) & \(+20.0\) & \(<0.001\) & \(42.4\) & \(43.7\) & \(+1.26\) & \(0.37\) \\
\hspace{1.2em}5 & \cellcolor{significantgreen}\(0.222\) & \(0.245\) & \(+0.023\) & \(+10.5\) & \(<0.001\) & \(42.4\) & \(42.8\) & \(+0.34\) & \(1.0\) \\
\hspace{1.2em}12 & \cellcolor{significantgreen}\(0.218\) & \(0.236\) & \(+0.018\) & \(+8.1\) & \(<0.001\) & \(42.4\) & \(43.1\) & \(+0.67\) & \(1.0\) \\
\bottomrule\end{tabular}}
\iflatexml
\setlength{\experimentnoteswidth}{\linewidth}
\else
\ifdim\wd\experimentbox>\textwidth\resizebox{\textwidth}{!}{\usebox{\experimentbox}}\else\usebox{\experimentbox}\fi
\fi
\end{table*}

\begin{table}[htbp]
\centering\small\setstretch{1}
\caption{E5. Pairwise RPS differences by modality.}\label{tab:e5-v2-pairwise}
\setlength{\tabcolsep}{2.5pt}\renewcommand{\arraystretch}{1.08}
\begin{tabular*}{\columnwidth}{@{\extracolsep{\fill}}lrrr@{}}\toprule
Contrast & $\Delta$RPS & \% & $p$ \\\midrule
\multicolumn{4}{@{}l}{\textbf{Text tasks}} \\
Calibrated -- Direct & \(-0.0295\) & \(-23.8\) & \(0.004\) \\
Direct + profiles -- Direct & \(-0.0058\) & \(-4.7\) & \(0.37\) \\
Range panel -- Direct & \(0.0284\) & \(+23.0\) & \(0.099\) \\
Single-rating panel -- Direct & \(0.0796\) & \(+64.3\) & \(0.002\) \\
Direct + profiles -- Calibrated & \(0.0237\) & \(+25.1\) & \(0.012\) \\
Range panel -- Calibrated & \(0.0580\) & \(+61.5\) & \(0.004\) \\
Single-rating panel -- Calibrated & \(0.1092\) & \(+115.8\) & \(0.004\) \\
Range panel -- Direct + profiles & \(0.0343\) & \(+29.0\) & \(0.013\) \\
Single-rating panel -- Direct + profiles & \(0.0855\) & \(+72.4\) & \(<0.001\) \\
Single-rating panel -- Range panel & \(0.0512\) & \(+33.6\) & \(<0.001\) \\
\midrule
\multicolumn{4}{@{}l}{\textbf{Image tasks}} \\
Calibrated -- Direct & \(-0.0529\) & \(-41.4\) & \(0.003\) \\
Direct + profiles -- Direct & \(-0.0045\) & \(-3.5\) & \(0.058\) \\
Range panel -- Direct & \(0.0087\) & \(+6.8\) & \(0.058\) \\
Single-rating panel -- Direct & \(0.0624\) & \(+48.8\) & \(<0.001\) \\
Direct + profiles -- Calibrated & \(0.0484\) & \(+64.7\) & \(0.003\) \\
Range panel -- Calibrated & \(0.0616\) & \(+82.3\) & \(0.003\) \\
Single-rating panel -- Calibrated & \(0.1152\) & \(+154.1\) & \(0.003\) \\
Range panel -- Direct + profiles & \(0.0132\) & \(+10.7\) & \(0.001\) \\
Single-rating panel -- Direct + profiles & \(0.0668\) & \(+54.2\) & \(<0.001\) \\
Single-rating panel -- Range panel & \(0.0537\) & \(+39.4\) & \(<0.001\) \\
\bottomrule\end{tabular*}
\end{table}

\section{Numerical Correction Methods}
\subsection{Population and Personal Calibration of Rating Predictions in E3}
\label{app:rating-calibration}

In E3, population correction is calculated as the delta between the LLM's neutral prediction and a simple mean over other people's historical ratings in the dataset. We then apply the correction:
\[
\text{Calibrated rating}=\text{neutral prediction}+\text{population correction}.
\]
For example, if the model underestimates ratings by 0.5 points on average, we add 0.5 to its prediction.

We then calculate the person-specific component with the average difference using only the target person's available history.
This gives a personal correction, which we blend with the population correction:
\[
\begin{aligned}
\text{Calibrated}={}&\text{neutral prediction}+\text{population correction}\\
&+w\,(\text{personal correction}-\text{population correction}),\\
w={}&\frac{\text{history length}}{\text{history length}+\lambda}.
\end{aligned}
\]
The weight $w$ controls how much we use the person's own correction. For example, a neutral prediction of 3, a population correction of 0.5, a personal correction of 1, and $w=0.6$ give $3+0.5+0.6\times(1-0.5)=3.8$. Both calibration methods clip the final prediction to the dataset's rating-scale limits.

For a fixed positive $\lambda$, a longer history gives the person's own correction more weight. When $\lambda=0$, we use the personal correction without shrinkage. We divide people into five folds. For each held-out fold, we select $\lambda$ from $\{0,0.5,1,2,4,8,16,32,64\}$ by minimizing mean absolute error averaged within people and then across people in the other four folds. Selection is performed separately for each model, dataset, and phrasing, using the available history lengths.

\subsection{Calibrated Direct Distribution in E5}\label{app:rq3-details}
For each dataset, outcome, and panel design, we select five calibration items and draw five ratings with replacement from each item's empirical human distribution.
The correction is the average difference in mean rating between human and model output.
The human spread estimate is the standard deviation of the sampled ratings after subtracting each item's sampled mean.
The model spread estimate is the square root of the average predicted variance on the same five calibration items.
Their ratio gives a shared spread multiplier, $a=\mathrm{SD}_{\mathrm{human}}/\mathrm{SD}_{\mathrm{model}}$.
For each evaluation item, we transform rating value $x$ as $x'=\mu+\mathrm{correction}+a(x-\mu)$, where $\mu$ is its direct predicted mean, carrying its probability to the transformed value.
Values outside the rating scale are clipped to the endpoints, and probability at a fractional value is divided between adjacent options in proportion to their distances.
If the model spread on the calibration items is zero, we use $a=1$.
We repeat the procedure over 200 splits, excluding calibration items from evaluation.
Calibration items are selected from the shared item intersection across models within each dataset, outcome, and panel design.

\begin{revblock}

\section{Prompt Phrasings}
\label{app:phrasing}
In all experiments except E5, we wrote each prompt template in two phrasings that differ only in wording.\revnote{R2 (points 2, 5): phrasing rationale and per-phrasing results.}
We average the results of the two phrasings within each item before testing, and we report each contrast under each phrasing in the supplementary material.
To check whether the two phrasings produce consistent outputs, we compare them on the same items.
The two phrasings produced the same label in 88--92\% of E1 judgments and the same correct or incorrect outcome in 95--96\% of E2 answers.
In E3, rating predictions from the two phrasings correlated at 0.59--0.85.
We then test whether each effect differs between phrasings, with Holm correction within each experiment (75 tests in E1, 15 in E2, 162 in E3, 9 in E4, and 12 in E6).
Two differences were significant: the increase in false positive rate from persona prompting on image tasks in E1 ($+3.5$ vs.\ $+7.1$ percentage points) and the increase in error from irrelevant needs on text tasks in E2 ($+0.3$ vs.\ $+1.9$ percentage points).

\section{Non-LLM Baselines for E3}
\label{app:baselines}
In E3 (Section~\ref{exp:3}), calibrated history and few-shot prompting use the person's past ratings together with the LLM.
Their improvements over neutral prompting could therefore come from the human ratings alone rather than from the LLM.
To test this, we compare each method with a matching non-LLM baseline that uses the same ratings without an LLM: a \textit{non-LLM calibrated} baseline for calibrated history and a \textit{non-LLM similarity-weighted} baseline for few-shot prompting.
In this appendix, we describe the baselines and their detailed results.

We represent each item with an embedding of its content.\revnote{R3: method and results of the non-LLM baselines.}
For text, we use all-mpnet-base-v2~\cite{reimers2019sentencebert}.
For images, we use a CLIP ViT-B/32 image encoder~\cite{radford2021clip} trained on LAION-2B~\cite{cherti2023reproducible}.
In both baselines, we first predict how people in general rate an item with a ridge regression from the embeddings to other people's ratings, excluding all ratings of the target item and all ratings by the target person.
We choose the ridge penalty by cross-validation that leaves out one item at a time.
In the non-LLM calibrated baseline, we then add the person's average difference from the regression on their history items, shrunk toward zero with the same weighting as calibrated history (Appendix~\ref{app:rating-calibration}).
In the non-LLM similarity-weighted baseline, we instead weight each history difference by the similarity between the history item and the target item.
We choose these settings with the same five folds of people as calibrated history.

We report all results in Table~\ref{tab:e3-baselines}.
We report the rating and ranking error of all methods at all history lengths in the supplementary material.

\begin{table}[htbp]
  \centering
  \small
\setstretch{1}
\caption{E3. Rating error (nMAE, lower is better) averaged over 200 people per modality. LLM results are also averaged across models.}\label{tab:e3-baselines}
\setlength{\tabcolsep}{2pt}\renewcommand{\arraystretch}{1.08}
\begin{tabular*}{\columnwidth}{@{\extracolsep{\fill}}lrrrrrrr@{}}\toprule
 & & \multicolumn{3}{c}{Calibrated history} & \multicolumn{3}{c}{Few-shot prompting} \\\cmidrule(lr){3-5}\cmidrule(lr){6-8}
Tasks & \shortstack{History\\items} & LLM & Non-LLM & $p$ & LLM & Non-LLM & $p$ \\\midrule
Text & 1 & \cellcolor{significantgreen}0.196 & 0.214 & 0.029 & 0.208 & 0.214 & 1.000 \\
 & 5 & \cellcolor{significantgreen}0.185 & 0.202 & 0.029 & 0.189 & 0.201 & 0.186 \\
 & 12 & \cellcolor{significantgreen}0.183 & 0.199 & 0.037 & \cellcolor{significantgreen}0.173 & 0.199 & 0.003 \\\midrule
Image & 1 & 0.236 & 0.231 & 0.437 & 0.283 & \cellcolor{significantgreen}0.228 & $<$0.001 \\
 & 5 & 0.222 & 0.216 & 0.366 & 0.245 & \cellcolor{significantgreen}0.215 & $<$0.001 \\
 & 12 & 0.218 & 0.213 & 0.437 & 0.236 & \cellcolor{significantgreen}0.213 & 0.001 \\
\bottomrule\end{tabular*}
\par\smallskip\noindent\begin{minipage}{\columnwidth}
\footnotesize
Each $p$ compares an LLM method with its non-LLM baseline after Holm correction within modality. Green marks adjusted $p<0.05$.
\end{minipage}
\end{table}

\section{Summaries across Datasets and Models}
\label{app:meta}
In our main analyses, we combine the items from all datasets in an experiment and test each contrast once on the combined items (Section~\ref{sec:experiments-method}).
We estimate each contrast within each dataset and then combine the estimates with a random-effects meta-analysis using restricted maximum likelihood~\cite{viechtbauer2005bias}, and compute confidence intervals with the Hartung--Knapp--Sidik--Jonkman method~\cite{inthout2014hksj}.\revnote{Meta-review (1), R1: method and full results of the dataset- and model-level summaries.}
We report $I^2$ and a 95\% prediction interval.
$I^2$ is the share of the variation between datasets beyond what sampling error would produce. Values near 0 mean the effect is similar in every dataset, and values near 1 mean it differs widely between datasets.
In E5, calibration improved over direct prompting consistently on text tasks ($-0.029$ RPS, $I^2=0$), but the improvement varied on image tasks ($-0.053$, 95\% CI $-0.143$ to $0.037$, $I^2=0.99$).
We report the pooled effect, confidence interval, $I^2$, and prediction interval for all contrasts in Tables~S2--S4 of the supplementary material.
We also estimate the key contrast behind each guideline separately for each model and report these effects in Table~S5 of the supplementary material.

\end{revblock}









\end{document}